\documentclass[a4paper,11pt,reqno]{amsart}

\usepackage[utf8]{inputenc}
\usepackage{amssymb, amsmath, bm}
\usepackage{mathrsfs}
\usepackage{appendix}

\allowdisplaybreaks

\newtheorem{thm}{Theorem}[section]
\newtheorem{prp}[thm]{Proposition}
\newtheorem{lem}[thm]{Lemma}
\newtheorem{dfn}[thm]{Definition}

\newtheorem{cor}[thm]{Corollary}
\newtheorem{example}[thm]{Example}

\newtheorem{remark}[thm]{Remark}

\newcommand{\pa}{\partial}

\begin{document}

\title[]{Multicomponent bosonic hierarchies associated with affine  and toroidal Lie algebras of type
$A$}
\author[]{Yi Yang$^*$}
	\thanks{*Corresponding author.}
\dedicatory {College of Mathematics and Informatics,\\ South China Agricultural University
\\
Guangzhou, 510642, China  \\
Email address:   yangy875@mail2.sysu.edu.cn}
\begin{abstract}
In this paper, we construct affine and toroidal bosonic hierarchies from level
$-1$ charged-boson representations of
affine Lie algebra $\widehat{\mathfrak{sl}}_n$ and toroidal  Lie algebra
$\mathfrak{sl}^{\mathrm{tor}}_n$. For each partition
$[n_1,\ldots,n_N]$, relabelling the charged-boson modes yields
their multicomponent forms. Applying multicomponent
Friedan--Martinec--Shenker bosonization, we derive explicit Hirota
bilinear equations.  For affine orbit vectors $\tau_j$ with $|j|\leq n$,
we establish a reduction of the time variables
in the associated scalar tau functions.
Under stated time assumptions, we derive low-order
nonautonomous equations, including the cylindrical KdV
and Painlev\'e XXXIV equations. We also construct explicit affine and toroidal
tau-function solutions from group orbits.\\
\textbf{Keywords}: Multicomponent free bosons;
FMS bosonization; Toroidal Lie algebras;
Hirota bilinear equations
\end{abstract}
\maketitle

\section{Introduction}
\label{sec:introduction}

Integrable systems play an important role in the study of Lie theory \cite{Kac1990}, algebraic geometry, and mathematical physics\cite{Adler2004,Babelon2003,Miwa2000Solitons}.
A fundamental representation-theoretic approach to integrable
hierarchies is based on bilinear identities for tau functions\cite{Harnad2021,Hollowood1993}.
Free fermions\cite{AlexandrovZabrodin2013} provide a classical realization of this approach:
bilinear identities satisfied by suitable vectors in fermionic
Fock spaces extend to their group orbits because the
corresponding operators commute with the diagonal Lie algebra
action. The boson--fermion correspondence maps these orbit
vectors to tau functions and converts the bilinear identities
into Hirota bilinear equations.
This mechanism underlies the constructions of the KP, BKP,
and DKP hierarchies and related modified and multicomponent
versions by Date--Jimbo--Kashiwara--Miwa and subsequent
authors
\cite{Date1983,DJKMB,Jimbo1983,Kac2023,Takasaki2018,Zabrodin2021}.
These constructions relate the differential equations of an
integrable hierarchy to the structure of the underlying Lie
algebra and its representation.
Other Lie-algebraic approaches include the vertex-operator
construction of Kac--Wakimoto \cite{Kac1989}
and the affine Lax-operator construction of
Drinfeld--Sokolov \cite{Drinfeld}.

A parallel line of construction starts from free bosons\cite{Kac1998}. Their modes satisfy canonical commutation relations, in contrast to the anticommutation relations of free fermions, and they also play an important role in the construction of integrable hierarchies and the study of their tau functions. Free-boson methods have been applied to the CKP and modified CKP hierarchies, yielding bosonization formulae and explicit constructions of tau functions and solutions
\cite{vanCKP,Wang2025, Yang2021}.

For charged free bosons, a central tool is the
Friedan--Martinec--Shenker (FMS) bosonization \cite{FMS}, also known
as the boson--boson correspondence. Developed in
superstring theory to bosonize the superconformal ghosts
arising from gauge fixing world-sheet supersymmetry, it
admits a lattice formulation that realizes charged
free-boson fields as vertex operators
\cite{FMS,BakalovFleisher2015,JingLi}.
This realization converts bilinear identities on the tensor
square of the charged-boson Fock space into residue
identities, which can then be expanded into Hirota
bilinear equations. This correspondence provides the link between charged-boson representations and the differential equations of the associated hierarchies, and motivates the search for a bosonic counterpart of the free-fermion constructions discussed above.

Bakalov and Fleisher combined FMS bosonization with the
Wakimoto realization to construct integrable hierarchies
associated with $\widehat{\mathfrak{sl}}_2$ at arbitrary level
\cite{BakalovFleisher2015}.
Working with the level-$-1$ charged-boson representation of
$\widehat{\mathfrak{gl}}_{\infty}$, Jing and Li studied
bosonic tau functions and constructed explicit examples in
a completion of the Fock space \cite{JingLi}.
Zhang, Cheng, Shen, and Hu subsequently constructed a
modified bosonic integrable hierarchy using charged free
bosons, derived its Hirota equations through FMS bosonization,
and obtained explicit solutions \cite{Zhang2024}. Their work demonstrates that the
charged-boson formalism leads to a genuine analogue of the KP and modified
KP hierarchies and provides an important starting point for studying
bosonic reductions and their differential equations.

In the fermionic theory, affine Lie algebras give rise to
reduced KP-type hierarchies through their vertex-operator
realizations. For untwisted affine Lie algebras of simply
laced type, the realizations of the basic representations
are associated with conjugacy classes in the Weyl group
through the corresponding Heisenberg subalgebras
\cite{Kac-Peterson,Kac2023,Kroode-gln}. In type $A_{n-1}$, these classes correspond to partitions
\[
    [n_1,\ldots,n_N],
    \qquad
    n_1  \geq \dots \geq n_N \geq 1,
    \qquad
    \sum_{i=1}^{N}n_i=n.
\]
Each partition determines a multicomponent fermionic
realization of the affine algebra and a corresponding
reduction of the $N$-component KP hierarchy, known as the
$[n_1,\ldots,n_N]$-KdV hierarchy
\cite{Kac2003,Kac2023,Kroode-gln}.
The one-part partition $[n]$ gives the $n$-th
Gelfand--Dickey hierarchy \cite{Dickey2003}.
The partition thus links the choice of affine realization
to the multicomponent structure of the reduced hierarchy.

Motivated by the partition-dependent affine constructions
in the fermionic theory and the modified bosonic hierarchy
 \cite{Zhang2024}, we construct multicomponent bosonic
hierarchies associated with partitions
of $n$.
We first construct a level $-1$ bosonic representation of
$\widehat{\mathfrak{sl}}_n$ and a family of bilinear residue
operators on its tensor square that commute with the
diagonal affine action.
Using these operators, we derive bilinear identities for
the associated tau vectors.
For a partition $n=n_1+\cdots+n_N$, we reorganize the
charged-boson modes into $N$ mutually commuting
components. The partition data enter explicitly
into the resulting bilinear residue operators.
Applying multicomponent FMS bosonization, we obtain
Hirota bilinear equations for the multicomponent
bosonic hierarchy.  In the one-component case, these equations include  the bosonic KP and modified bosonic KP hierarchies\cite{JingLi,Zhang2024}.
This construction extends the partition-dependent
approach to affine integrable hierarchies to
level $-1$ charged-boson representations. We also establish a reduction of the time variables
for affine orbit vectors with $|j|\le n$.
Low-order identities under explicit time assumptions
yield nonautonomous equations,
including the cylindrical KdV equation\cite{Iordansky1959,Maxon1974},
the Painlev\'e XXXIV equation\cite{Ince1956},and coupled
multicomponent systems.

The second main direction of this paper concerns toroidal Lie
algebras. Toroidal Lie algebras are universal central extensions
of multiloop algebras and constitute higher-dimensional analogues
of affine Kac--Moody algebras\cite{Moody1990}. Their representations play an
important role in the construction of integrable hierarchies
involving additional independent variables
\cite{Billig1999,Takeshi2001,Iohara2000,Kakei2001,Kakei2002,
Ohta2003,Ogawa2008,YangCheng2024,Yang2024BMTH}.
The associated integrable structures also have close connections
with Gromov--Witten theory \cite{Takasaki2010}.

Lattice vertex algebras provide a systematic framework for
extending affine representations to the toroidal setting.
Bakalov and Kirk constructed representations of twisted
toroidal Lie algebras from twisted modules over tensor products
of affine and lattice vertex algebras \cite{Bakalov2021}.
More recently, Wu and Yang used a lattice vertex algebra
to obtain a homogeneous realization of a type~$A$ toroidal
Lie algebra and derive the associated Hirota bilinear hierarchy.
They also established its Lax formulation and identified it
as an extension of a reduction of the multicomponent KP
hierarchy \cite{WuYang2025}.

Following this vertex-algebraic approach, we use auxiliary
lattice vertex operators to extend the level-$-1$
charged-boson representation of $\widehat{\mathfrak{sl}}_n$
to $\mathfrak{sl}_n^{\mathrm{tor}}$.
We construct bilinear operators commuting with the diagonal
toroidal action and apply multicomponent FMS bosonization
to derive explicit Hirota equations
for the multicomponent toroidal bosonic hierarchy.
The resulting system retains the affine bilinear identities
and introduces additional differential relations involving
the toroidal time variables.

The paper is organized as follows.
Section~2 introduces charged free bosons, constructs
level-$-1$ representations of
$\widehat{\mathfrak{sl}}_n(\mathbb C)$ and
$\mathfrak{sl}_n^{\mathrm{tor}}$, and  defines the associated
affine and toroidal bilinear hierarchies.
Section~3 introduces multicomponent charged
free bosons and develops the corresponding FMS bosonization. Section~4
derives the Hirota bilinear equations, presents explicit low-order
differential equations under stated assumptions on the time variables,
and constructs explicit affine and toroidal orbit solutions.

\section{The charged free bosons and Lie algebra representations}
In this section, we recall the definition and basic properties of charged free bosons and their Fock representation. We then construct the corresponding level-\(-1\) representations of the affine Lie algebra \(\widehat{\mathfrak{sl}}_n(\mathbb{C})\) and the toroidal Lie algebra \(\mathfrak{sl}_n^{\mathrm{tor}}\). By introducing the bilinear operators \(\Omega_k\) and their toroidal analogues \(\Omega_k^{\mathrm{tor}}\), which commute with the corresponding diagonal actions,  we derive the affine bosonic hierarchy and toroidal bosonic hierarchy  associated with these representations, respectively.
\subsection{The charged free bosons}
Let $\mathcal{W}$ be the unital associative algebra over
$\mathbb{C}$ generated by $\phi_i,\phi_i^*$,
$i\in\mathbb{Z}$, with relations
\begin{equation}
\label{eq:boson-relations}
    [\phi_i,\phi_j^*]=\delta_{i+j,0},
    \qquad
    [\phi_i,\phi_j]=[\phi_i^*,\phi_j^*]=0,
\end{equation}
where  $[a,b]=ab-ba$. The associated generating fields are
\begin{equation*}
    \phi(z)=\sum_{i\in\mathbb{Z}}\phi_i z^{-i-1},
    \qquad
    \phi^*(z)=\sum_{i\in\mathbb{Z}}\phi_i^* z^{-i}.
\end{equation*}

Let $\mathcal{F}$ be the Fock module generated by a vacuum
vector $|0\rangle$ satisfying
\begin{equation}
\label{eq:boson-vacuum}
    \phi_i|0\rangle=0 \quad (i\geq0),
    \qquad
    \phi_i^*|0\rangle=0 \quad (i>0).
\end{equation}
As a vector space,
\[
    \mathcal{F}
    \cong
    \mathbb{C}
    [\phi_{-1},\phi_{-2},\ldots,
     \phi_0^*,\phi_{-1}^*,\ldots]|0\rangle.
\]

Define the current
\[
    J(z)=:\phi(z)\phi^*(z):
    =\sum_{k\in\mathbb{Z}}J_k z^{-k-1}.
\]
Its zero mode
\[
    J_0=\sum_{i\in\mathbb{Z}}:\phi_{-i}\phi_i^*:,
\]
acts locally finitely on $\mathcal{F}$ and satisfies
\begin{equation*}
    [J_0,\phi_i]=-\phi_i,
    \qquad
    [J_0,\phi_i^*]=\phi_i^*,
    \qquad
    J_0|0\rangle=0.
\end{equation*}
Here $:\phi_{-i}\phi_j^*:$ is the normal order product given by $\phi_j^*\phi_{-i}$ for $j\leq0$ and  $\phi_{-i}\phi_j^*$ for $j>0$. Thus $\mathcal{F}$ decomposes into charge subspaces
\begin{equation*}
    \mathcal{F}
    =
    \bigoplus_{m\in\mathbb{Z}}\mathcal{F}^{(m)},
    \qquad
    \mathcal{F}^{(m)}
    =
    \{v\in\mathcal{F}\mid  J_0 v=-mv\}.
\end{equation*}
Here the charge is the eigenvalue of $-J_0$.
More explicitly, a monomial
\[
    \phi_{-i_1}\cdots\phi_{-i_r}
    \phi_{-j_1}^*\cdots\phi_{-j_s}^*
    |0\rangle,
    \qquad i_\alpha\geq1,\quad j_\beta\geq0,
\]
has charge $r-s$.

For $n>0$, define
\begin{equation*}
    |-n\rangle
    =
    \phi_{-n}\cdots\phi_{-1}|0\rangle,
    \qquad
    |n\rangle
    =
    \phi_{-n+1}^*\cdots\phi_0^*|0\rangle.
\end{equation*}
These vectors satisfy
\begin{equation*}
    J_0|-n\rangle=-n|-n\rangle,
    \qquad
    J_0|n\rangle=n|n\rangle.
\end{equation*}
Hence $|m\rangle\in\mathcal{F}^{(-m)}$ for every
$m\in\mathbb{Z}$. Moreover, the vacuum conditions and
\eqref{eq:boson-relations} for $n>0$ imply
\begin{equation}
\label{eq:charged-vector-annihilation}
\begin{aligned}
    \phi_m|n\rangle&=0 \quad(m\geq n),
    &\qquad
    \phi_m|-n\rangle&=0 \quad(m\geq0),\\
    \phi_m^*|n\rangle&=0 \quad(m>0),
    &\qquad
    \phi_m^*|-n\rangle&=0 \quad(m>n).
\end{aligned}
\end{equation}

\subsection{The bosonic realization of affine Lie algebra $\widehat{\mathfrak{sl}}_n(\mathbb{C})$}
In this subsection, we obtain a level-$-1$ bosonic
representation of $\widehat{\mathfrak{sl}}_n(\mathbb C)$
by first realizing the central extension of the finite-band infinite matrix algebra on the charged free-boson Fock space and then restricting this representation along the \(n\)-periodic matrix embedding of \(\widehat{\mathfrak{sl}}_n(\mathbb C)\).

 Let $\mathfrak{a}$ denote the Lie algebra of finite-band
infinite matrices
\[
    \mathfrak{a}
    =
    \left\{
        A=(a_{ij})_{i,j\in\mathbb{Z}}
        \;\middle|\;
        a_{ij}=0 \text{ for } |i-j|>M
        \text{ for some } M\geq0
    \right\}.
\]
The standard matrix units satisfy
\[
    [E_{ij},E_{kl}]_0
    =
    \delta_{jk}E_{il}-\delta_{il}E_{kj}.
\]
Set
\[
    P=\operatorname{diag}\bigl(\theta(i)\bigr)_{i\in\mathbb{Z}},
    \qquad
    \theta(i)=
    \begin{cases}
        1,&i>0,\\
        0,&i\leq0.
    \end{cases}
\]
The bilinear form
\[
    \omega(A,B)=\operatorname{Tr}\bigl(A[P,B]\bigr)
\]
defines a $2$-cocycle on $\mathfrak{a}$. The trace is well
defined since $[P,B]$ has finite support. In particular,
\[
    \omega(E_{ij},E_{kl})
    =
    \delta_{jk}\delta_{il}
    \bigl(\theta(j)-\theta(i)\bigr).
\]
Let $\widehat{\mathfrak{a}}=\mathfrak{a}\oplus\mathbb{C}c$
be the corresponding central extension, with bracket
\begin{equation*}
    [A+\alpha c,B+\beta c]
    =
    [A,B]_0+\omega(A,B)c.
\end{equation*}

\begin{prp}\cite{Zhang2024}
\label{prop:free-boson-matrix-realization}
The assignments
\begin{equation}
\label{eq:free-boson-matrix-realization}
    \rho_\infty(A)
    =
    -\sum_{i,j\in\mathbb{Z}}
    a_{ij}:\phi_{-i}\phi_j^*:,
    \qquad
    \rho_\infty(c)=-\operatorname{Id}_{\mathcal{F}},
\end{equation}
define a representation of $\widehat{\mathfrak{a}}$ on
$\mathcal{F}$.
\end{prp}

Fix $n\geq2$. The derived affine Lie algebra associated with
$\mathfrak{sl}_n$ is
\[
    \widehat{\mathfrak{sl}}_n(\mathbb{C})
    =
    \mathfrak{sl}_n\otimes\mathbb{C}[s,s^{-1}]
    \oplus\mathbb{C}K,
\]
with bracket
\begin{equation*}
    [X\otimes s^m,Y\otimes s^\ell]
    =[X,Y]\otimes s^{m+\ell}+
    m\delta_{m+\ell,0}\operatorname{tr}(XY)K,
    \qquad [K,\widehat{\mathfrak{sl}}_n(\mathbb{C})]=0.
\end{equation*}

The affine algebra $\widehat{\mathfrak{sl}}_n(\mathbb{C})$ admits a
realization by $n$-periodic infinite matrices
\cite[Section 2.3]{Takeshi2001}. More precisely, for
$X=(x_{ab})_{0\leq a,b<n}\in\mathfrak{sl}_n$, the formulas
\begin{equation}
\label{eq:affine-embedding}
\begin{aligned}
    \iota_n(X\otimes s^m)
    &=
    \sum_{a,b=0}^{n-1}x_{ab}
    \sum_{r\in\mathbb{Z}}
    E_{n(r-m)+a+1,\;nr+b+1},
    \qquad m\in\mathbb{Z},\\
    \iota_n(K)&=c
\end{aligned}
\end{equation}
define an embedding
$\iota_n:\widehat{\mathfrak{sl}}_n(\mathbb{C})
\hookrightarrow\widehat{\mathfrak{a}}$.
We henceforth identify $\widehat{\mathfrak{sl}}_n(\mathbb{C})$
with its image.

Set
\[
    \rho_n=\rho_\infty\circ\iota_n.
\]

\begin{remark}
Under the periodic-matrix embedding, an element
$B\in\mathfrak{sl}_n[s^{\pm1}]$ is represented by $B=\sum_{i,j\in\mathbb Z}b_{ij}E_{i,j}\in\widehat{\mathfrak{a}}$ with
    $ b_{i+n,j+n}=b_{ij}.$
Replacing $m$ by $m+q$ in
\eqref{eq:affine-embedding} gives $
    s^qB
    =
    \sum_{i,j\in\mathbb Z}b_{ij}E_{i-nq,j}, q\in\mathbb Z. $
Consequently, $
    \rho_n(s^qB)
    =
    -\sum_{i,j\in\mathbb Z}
    b_{ij}:\phi_{nq-i}\phi_j^*:.$
\end{remark}

The principal generating series of this representation
can be expressed directly in terms of the bosonic fields, introduce the generating series
\[
    \mathcal{E}(\lambda,\mu)
    =
    \sum_{i,j\in\mathbb{Z}}
    E_{i,j}\lambda^{i-1}\mu^{-j}.
\]
For each $n$th root of unity $\zeta\neq1$, define
$E_h^{(\zeta)}$ by
\begin{equation*}
    \mathcal{E}(\lambda,\zeta\lambda)
    =
    \sum_{h\in\mathbb{Z}}
    E_h^{(\zeta)}\lambda^{-h-1},
    \qquad
    E_h^{(\zeta)}
    =
    \sum_{i\in\mathbb{Z}}
    \zeta^{-i-h}E_{i,i+h}.
\end{equation*}
Set
\begin{equation*}
    \Lambda_h
    =
    \sum_{i\in\mathbb{Z}}E_{i,i+h},
    \qquad h\in\mathbb{Z}\setminus n\mathbb{Z}.
\end{equation*}
By \cite[Proposition 1]{Takeshi2001}, the elements
\[
    E_h^{(\zeta)}
    \quad
    (h\in\mathbb{Z},\ \zeta^n=1,\ \zeta\neq1),
    \qquad
    \Lambda_h
    \quad
    (h\in\mathbb{Z}\setminus n\mathbb{Z})
\]
form a basis of
$\iota_n(\mathfrak{sl}_n[s,s^{-1}])$.
Together with $c$, they give a basis of
$\iota_n(\widehat{\mathfrak{sl}}_n(\mathbb{C}))$.

\begin{prp}
\label{prop:affine-bosonic-realization}
The representation $\rho_\infty$ restricts to a level $-1$
representation $\rho_n$ of $\widehat{\mathfrak{sl}}_n(\mathbb{C})$ on
$\mathcal{F}$, given by $\rho_n(K)
    =-\operatorname{Id}_{\mathcal{F}}$ and
\begin{equation}
\label{eq:affine-principal-realization}
\begin{aligned}
    \rho_n(\mathcal{E}(\lambda,\zeta\lambda))
    &=
    -:\phi(\lambda)\phi^*(\zeta\lambda):,
    &&\zeta^n=1,\quad\zeta\neq1,\\
    \rho_n(\Lambda_h)
    &=
    -\sum_{i\in\mathbb{Z}}
    :\phi_{-i}\phi_{i+h}^*:,
    &&h\notin n\mathbb{Z},
\end{aligned}
\end{equation}
Moreover, each charge subspace $\mathcal{F}^{(m)}$ is
invariant under $\rho_n$.
\end{prp}
\begin{proof}
The representation and its level follow from
Proposition~\ref{prop:free-boson-matrix-realization} and
\eqref{eq:affine-embedding}. By \eqref{eq:boson-relations},
\[
    [J_0,:\phi_p\phi_q^*:]=0,
    \qquad p,q\in\mathbb{Z}.
\]
Hence $[J_0,\rho_n(X)]=0$ for every
$X\in\widehat{\mathfrak{sl}}_n$. For
$v\in\mathcal{F}^{(m)}$, it follows that
\[
    J_0\bigl(\rho_n(X)v\bigr)
    =\rho_n(X)J_0v
    =-m\,\rho_n(X)v.
\]
Thus $\rho_n(X)v\in\mathcal{F}^{(m)}$, proving that
each charge subspace is invariant under $\rho_n$.
\end{proof}
\subsection{The affine bosonic hierarchy}
For each $k\geq0$, define the bilinear
operator
\begin{equation}
\label{eq:gd-bilinear-operator}
    \Omega_k
    =
    \operatorname{Res}_{z}
    z^{kn}\phi(z)\otimes\phi^*(z)
    =
    \sum_{i\in\mathbb{Z}}
    \phi_i\otimes\phi_{kn-i}^*.
\end{equation}
Here $\operatorname{Res}_z$ denotes the coefficient of
$z^{-1}$. The sum is well defined on the algebraic tensor product
$\mathcal{F}\otimes\mathcal{F}$. Indeed, for fixed
$v,w\in\mathcal{F}$, one has $\phi_i v=0$ for all
sufficiently large $i$, and $\phi_{kn-i}^*w=0$ for all
sufficiently negative $i$. Thus only finitely many
summands act nontrivially on $v\otimes w$.

\begin{lem}
\label{lem:gd-bilinear-invariance}
For every $k\geq0$ and
$X\in\widehat{\mathfrak{sl}}_n(\mathbb{C})$,
\begin{equation}
\label{eq:gd-diagonal-invariance}
    \left[
        \rho_n(X)\otimes1+1\otimes\rho_n(X),
        \Omega_k
    \right]=0.
\end{equation}
Moreover,
\begin{equation}
\label{eq:gd-reference-identity}
    \Omega_k\bigl(|-m\rangle\otimes|\ell\rangle\bigr)=0,
    \qquad m,\ell\geq0.
\end{equation}
\end{lem}
\begin{proof}
Let $B_{ab}=\rho_\infty(E_{ab})
=-:\phi_{-a}\phi_b^*:$. The commutation relations imply
\[
    [B_{ab},\phi_i]
    =
    \delta_{b+i,0}\phi_{-a},
    \qquad
    [B_{ab},\phi_j^*]
    =
    -\delta_{j-a,0}\phi_b^*.
\]
Consequently, for $A=(a_{ab})\in\mathfrak{a}$,
\begin{align*}
    &\left[
        \rho_\infty(A)\otimes1
        +1\otimes\rho_\infty(A),
        \Omega_k
    \right]=
    \sum_{a,b\in\mathbb{Z}}a_{ab}
    \left(
        \phi_{-a}\otimes\phi_{kn+b}^*
        -
        \phi_{kn-a}\otimes\phi_b^*
    \right).
\end{align*}
If $A$ belongs to the image of
$\mathfrak{sl}_n[s,s^{-1}]$, then $a_{a+n,b+n}=a_{ab}.$
Reindexing the second sum by
$(a,b)\mapsto(a+kn,b+kn)$ therefore gives zero.
The central element acts by a scalar, proving
\eqref{eq:gd-diagonal-invariance}.

For \eqref{eq:gd-reference-identity}. If $i\geq0$, then
$\phi_i|-m\rangle=0$. If $i<0$, then $kn-i>0$, so
$\phi_{kn-i}^*|\ell\rangle=0$. Hence every summand
annihilates $|-m\rangle\otimes|\ell\rangle$.
\end{proof}

To formulate the orbit construction formally, let
$X_1,\ldots,X_r\in\widehat{\mathfrak{sl}}_n(\mathbb{C})$ and set
\begin{equation*}
    G(\boldsymbol{\epsilon})
    =
    \exp\bigl(\epsilon_1\rho_n(X_1)\bigr)
    \cdots
    \exp\bigl(\epsilon_r\rho_n(X_r)\bigr),
\end{equation*}
where $\epsilon_1,\ldots,\epsilon_r$ are formal parameters.
The exponentials are interpreted as formal power series
in $\boldsymbol{\epsilon}$; each coefficient involves
only finitely many compositions of the operators
$\rho_n(X_i)$.
For $j\in\mathbb{Z}$, define
\begin{equation*}
    \tau_j
    =
    G(\boldsymbol{\epsilon})|j\rangle \in
    \mathcal{F}^{(-j)}[[\boldsymbol{\epsilon}]].
\end{equation*}
Then the following proposition is an immediate consequence
of Lemma~\ref{lem:gd-bilinear-invariance}.
\begin{prp}
\label{prop:bosonic-gd-bilinear-identities}
For $k\geq0$, the operator $\Omega_k$ defined in \eqref{eq:gd-bilinear-operator} satisfy
\begin{equation}
\label{eq:bosonic-gd-tensor-identities}
    \Omega_k(\tau_{-m}\otimes\tau_\ell)=0,
    \qquad m,\ell\geq0.
\end{equation}
\end{prp}

We refer  to  the system
\eqref{eq:bosonic-gd-tensor-identities} as
the \emph{affine bosonic hierarchy} associated with
the above charged-boson realization of
$\widehat{\mathfrak{sl}}_n(\mathbb C)$.
For $m=\ell=k=0$, this identity agrees,
after interchanging the tensor factors, with
the charged-boson bilinear identity of
Jing and Li \cite{JingLi}.
For $k=0$, the vectors constructed here satisfy
the bilinear identities of the modified bosonic
integrable hierarchy \cite{Zhang2024}.
The conditions with $k>0$ impose the additional
constraints associated with the $n$-periodic
affine realization.
\subsection{The bosonic realization of toroidal Lie algebra $\mathfrak{sl}_{n}^{\rm tor}$}
First, let us introduce the definition of toroidal Lie algebra $\mathfrak{sl}_{n}^{\rm tor}$.
Let $d\geq1$ and set
\[
    R=\mathbb C[s^{\pm1},t_1^{\pm1},\ldots,t_d^{\pm1}].
\]
The module of K\"ahler differentials is
\[
    \Omega_R
    =
    R\,d\log s
    \oplus
    \bigoplus_{a=1}^{d}R\,d\log t_a,
\]
where $d\log s=s^{-1}ds$ and
$d\log t_a=t_a^{-1}dt_a$.

Let $\mathcal K=\Omega_R/dR$ be the quotient
as a $\mathbb C$-vector space, and denote the
class of $\omega\in\Omega_R$ by $\overline{\omega}$. The toroidal Lie algebra associated with
$\mathfrak{sl}_n$  is the universal central extension
\[
    \mathfrak{sl}_n^{\mathrm{tor}}
    =
    (\mathfrak{sl}_n\otimes R)\oplus\mathcal K,
\]
with Lie bracket
\begin{eqnarray*}
    &&[X\otimes f,Y\otimes g]=[X,Y]\otimes fg+\operatorname{tr}(XY)\overline{g\,df},\\
    &&[\mathcal K,\mathfrak{sl}_n^{\mathrm{tor}}]=0.
\end{eqnarray*}
where $X,Y \in \mathfrak{sl}_n$ and $f,g\in R$.

Define
\begin{align}
    K_0(p,\mathbf r)
    =\overline{s^pt^{\mathbf r}\,d\log s},\qquad
    K_a(p,\mathbf r)
    =\overline{s^pt^{\mathbf r}\,d\log t_a},
    \qquad 1\leq a\leq d.
\end{align}
The relations among these central elements are
\begin{equation}
\label{eq:toroidal-central-relations}
    pK_0(p,\mathbf r)
    +\sum_{a=1}^{d}r_aK_a(p,\mathbf r)=0.
\end{equation}
Introduce the polynomial space
\[
    \mathcal U_d
    =
    \mathbb C[e^{\pm u_0^{(a)}}\mid 1\leq a\leq d]
    \otimes
    \mathbb C[u_q^{(a)}\mid 1\leq a\leq d,\ q\geq1],
\]
and set
\[
    \mathcal F^{\mathrm{tor}}
    =\mathcal F\otimes\mathcal U_d,
    \qquad
    |0\rangle^{\mathrm{tor}}=|0\rangle\otimes1.
\]
For $\mathbf r=(r_1,\ldots,r_d)\in\mathbb Z^d$,
define the multiplication operators
\[
\begin{aligned}
    V_{\mathbf r}(z)
    &=
    \exp\left(\sum_{a=1}^{d}r_a u_0^{(a)}\right)
    \exp\left(
        \sum_{a=1}^{d}\sum_{q\geq1}
        r_a u_q^{(a)}z^q
    \right)=\sum_{q\geq0}V_{\mathbf r,q}z^q,\\
    H_a(z)
    &=\sum_{q\geq1}q u_q^{(a)}z^{q-1},
    \qquad 1\leq a\leq d.
\end{aligned}
\]
Introduce the generating series
\[
\begin{aligned}
    X_{\mathbf r}(z)
=\sum_{p\in\mathbb Z}
      (X\otimes s^pt^{\mathbf r})z^{-p-1},&\quad  X^\rho(z)
    =
    \sum_{p\in\mathbb Z}
    \rho_n(X\otimes s^p)z^{-p-1},\\
    K_{0,\mathbf r}(z)
=\sum_{p\in\mathbb Z}K_0(p,\mathbf r)z^{-p},&\quad K_{a,\mathbf r}(z)
    =\sum_{p\in\mathbb Z}K_a(p,\mathbf r)z^{-p-1},
\end{aligned}
\]
where  $t^{\mathbf r}=\prod_{a=1}^{d}t_a^{r_a}$.

The following construction extends
\cite[Section 2.2]{Takeshi2001}
to the present level $-1$ representation
and $d$ additional loop variables.

\begin{lem}\cite{Takeshi2001}
\label{lem:toroidal-extension}
The affine representation $\rho_n$ extends to
a representation $\rho^{\mathrm{tor}}$ of
$\mathfrak{sl}_n^{\mathrm{tor}}$ on
$\mathcal F^{\mathrm{tor}}$ by
\begin{equation}
\label{eq:toroidal-current-realization}
\begin{aligned}
    \rho^{\mathrm{tor}}(X_{\mathbf r}(z))
    &=
    X^\rho(z)\otimes V_{\mathbf r}(z),\\
    \rho^{\mathrm{tor}}(K_{0,\mathbf r}(z))
    &=
    -\operatorname{Id}_{\mathcal F}
    \otimes V_{\mathbf r}(z),\\
    \rho^{\mathrm{tor}}(K_{a,\mathbf r}(z))
    &=
    -\operatorname{Id}_{\mathcal F}
    \otimes H_a(z)V_{\mathbf r}(z),
    \qquad 1\leq a\leq d.
\end{aligned}
\end{equation}
\end{lem}

By Proposition~\ref{prop:affine-bosonic-realization},
the corresponding principal realization is
\begin{equation}
\label{eq:toroidal-principal-realization}
\begin{aligned}
    &\rho^{\mathrm{tor}}
    \bigl(\mathcal E(z,\zeta z)\otimes t^{\mathbf r}\bigr)=
    -:\phi(z)\phi^*(\zeta z):
    \otimes V_{\mathbf r}(z^n),
    \qquad \zeta^n=1,\quad\zeta\neq1,\\[2mm]
    &\rho^{\mathrm{tor}}
    (\Lambda_h\otimes t^{\mathbf r})
    =
    -\sum_{q\geq0}\sum_{i\in\mathbb Z}
    :\phi_{-i}\phi_{i+h+nq}^*:
    \otimes V_{\mathbf r,q},
    \qquad h\notin n\mathbb Z.
\end{aligned}
\end{equation}
These identities are understood coefficientwise,
with the principal generators regarded as elements
of $\mathfrak{sl}_n[s^{\pm1}]$.

\begin{remark}
The argument $z^n$ follows from the periodic
embedding. Indeed,
coefficient extraction in
\eqref{eq:toroidal-current-realization} gives
\[
    \rho^{\mathrm{tor}}(A\otimes t^{\mathbf r})
    =
    \sum_{q\geq0}\rho_n(s^qA)\otimes V_{\mathbf r,q},
    \qquad A\in\mathfrak{sl}_n[s^{\pm1}].
\]
Since $s^qE_h^{(\zeta)}=E_{h+nq}^{(\zeta)}$, then
\[
\begin{aligned}
    &\sum_{h\in\mathbb Z}
    \rho^{\mathrm{tor}}
    (E_h^{(\zeta)}\otimes t^{\mathbf r})z^{-h-1}=
    \left(\sum_{j\in\mathbb Z}
        \rho_n(E_j^{(\zeta)})z^{-j-1}\right)
    \otimes
    \left(\sum_{q\geq0}V_{\mathbf r,q}z^{nq}\right).
\end{aligned}
\]
The same argument applies to $\Lambda_h$.
\end{remark}
\begin{remark}
The central signs are determined by
$\rho_n(K)=-\operatorname{Id}_{\mathcal F}$.
In fact, the central contribution to the
commutator of the images of
$X\otimes s^pt^{\mathbf r}$ and
$Y\otimes s^qt^{\mathbf v}$ is
\[
    -\operatorname{tr}(XY)
    \sum_{j,k\geq0}(p+j)\delta_{p+q+j+k,0}
    \operatorname{Id}_{\mathcal F}
    \otimes V_{\mathbf r,j}V_{\mathbf v,k}.
\]
Using
$
    V_{\mathbf r}V_{\mathbf v}=V_{\mathbf r+\mathbf v},$
     and $
    (\partial_zV_{\mathbf r})V_{\mathbf v}
    =
    \sum_{a=1}^{d}r_aH_aV_{\mathbf r+\mathbf v},
$
The terms involving $p$ and $j$ reproduce,
respectively, the images of
$pK_0(p+q,\mathbf r+\mathbf v)$ and
$\sum_a r_aK_a(p+q,\mathbf r+\mathbf v)$.
\end{remark}

On $\mathcal F^{\mathrm{tor}}$, the bosonic fields
act on $\mathcal F$, while the auxiliary operators
act on $\mathcal U_d$. Define
\begin{equation}
\label{eq:toroidal-bilinear-operator}
    \Omega_k^{\mathrm{tor}}
    =
    \operatorname{Res}_z z^{kn}
    \sum_{\mathbf r\in\mathbb Z^d}
    \bigl(\phi(z)V_{\mathbf r}(z^n)\bigr)
    \otimes
    \bigl(\phi^*(z)V_{-\mathbf r}(z^n)\bigr),
    \qquad k\geq0.
\end{equation}
The sum over $\mathbf r$ is interpreted as a
formal delta distribution in the auxiliary
Laurent variables.
\begin{lem}
\label{lem:toroidal-bilinear-invariance}
For every $k\geq0$ and
$A\in\mathfrak{sl}_n^{\mathrm{tor}}$,
\[
    [\rho^{\mathrm{tor}}(A)\otimes1
      +1\otimes\rho^{\mathrm{tor}}(A),
      \Omega_k^{\mathrm{tor}}]=0.
\]
Moreover,
\begin{align}
    \Omega_k^{\mathrm{tor}}
    \bigl((|-m\rangle\otimes1)
          \otimes(|\ell\rangle\otimes1)\bigr)=0,
    \qquad m,\ell\geq0.\label{omegaktor}
\end{align}
\end{lem}

\begin{proof}
Let $u'$ and $u''$ denote the auxiliary variables
in the two tensor factors, and set
\[
    \Delta(w)=\sum_{\mathbf v\in\mathbb Z^d}
    V_{\mathbf v}(w;u')V_{-\mathbf v}(w;u'').
\]
Reindexing gives
\[
    \Delta(w)V_{\mathbf r}(w;u')
    =\Delta(w)V_{\mathbf r}(w;u'').
\]

For $A=X\otimes t^{\mathbf r}$ with
$X\in\mathfrak{sl}_n[s,s^{-1}]$, write
$\iota_n(X)=\sum_{a,b}a_{ab}E_{ab}$. Then
\[
    \rho^{\mathrm{tor}}(A)
    =-\sum_{p\geq0}\sum_{a,b}a_{ab}
      :\phi_{pn-a}\phi_b^*:\otimes V_{\mathbf r,p}.
\]
Using the boson commutators from
Lemma~\ref{lem:gd-bilinear-invariance},
the periodicity of $a_{ab}$, and
$\sum_{p\geq0}V_{\mathbf r,p}z^{np}
=V_{\mathbf r}(z^n)$, we obtain
\[
\begin{aligned}
&[\rho^{\mathrm{tor}}(A)\otimes1
  +1\otimes\rho^{\mathrm{tor}}(A),
  \Omega_k^{\mathrm{tor}}]\\
&=\operatorname{Res}_z z^{kn}\Delta(z^n)
 \sum_{a,b}a_{ab}
 \Bigl(
 V_{\mathbf r}(z^n;u')z^{b-1}
 \phi_{-a}\otimes\phi^*(z)-V_{\mathbf r}(z^n;u'')z^{-a}
 \phi(z)\otimes\phi_b^*
 \Bigr)\\
&=\operatorname{Res}_z z^{kn}
 \Delta(z^n)V_{\mathbf r}(z^n;u'')
 [\rho_n(X)\otimes1+1\otimes\rho_n(X),
   \phi(z)\otimes\phi^*(z)]\\
&=0.
\end{aligned}
\]
The last equality follows from
\eqref{eq:gd-diagonal-invariance}, since the
auxiliary factor contains only nonnegative
powers of $z^n$. The central images act by
multiplication on the auxiliary variables
and also commute with $\Omega_k^{\mathrm{tor}}$. At last, the  identity \eqref{omegaktor} follows similarly
from \eqref{eq:gd-reference-identity}, since every
auxiliary factor contributes a nonnegative
power of $z^n$.
\end{proof}

Let $G$ be a finite product of formal exponentials
of the represented toroidal generators, and define
\[
    \tau_j^{\mathrm{tor}}
    =G(|j\rangle\otimes1),
    \qquad j\in\mathbb Z.
\]
The formal parameters are understood as in the
affine construction. The preceding lemma gives
the following identities.

\begin{prp}
\label{prop:toroidal-bilinear-identities}
The vectors $\tau_j^{\mathrm{tor}}$ satisfy
\begin{equation}
\label{eq:toroidal-tensor-identity}
    \Omega_k^{\mathrm{tor}}
    \bigl(\tau_{-m}^{\mathrm{tor}}
          \otimes\tau_\ell^{\mathrm{tor}}\bigr)=0,
    \qquad k,m,\ell\geq0.
\end{equation}
\end{prp}
We call the system
\eqref{eq:toroidal-tensor-identity}
the \emph{toroidal bosonic hierarchy} associated
with the above representation of
$\mathfrak{sl}_n^{\mathrm{tor}}$.

\section{Multicomponent free bosons and the boson--boson correspondence}
In this section, we reformulate the affine and toroidal bilinear
identities using multicomponent charged free bosons and establish
the FMS bosonization needed for their subsequent conversion
into Hirota equations.
\subsection{Multicomponent free bosons}
We use a partition of $n$ to relabel the charged-boson modes
and decompose the affine and toroidal bilinear operators $\Omega_k$ and $\Omega_k^{\mathrm{tor}}$
into sums of component operators.

For $N\geq1$, fix positive integers $n_1,\ldots,n_N$ such that
$n_1+\cdots+n_N=n$ and $n_1  \geq \dots \geq n_N \geq 1$ , set
\[
   s_0=0,\quad s_i=\sum_{j=1}^{i}n_j,
    \qquad 1\leq i\leq N.
\]
The $N$-component bosons associated with this partition
are defined by
\begin{equation}
\label{eq:multicomponent-reindexing}
    \phi_{l+mn_i}^{(i)}
    =
    \phi_{s_{i-1}+l+mn},
    \qquad
    \phi_{-l-mn_i}^{(i)*}
    =
    \phi_{-s_{i-1}-l-mn}^*,
\end{equation}
where $0\leq l<n_i$ and $m\in\mathbb{Z}$.
The relations \eqref{eq:boson-relations} imply
\begin{equation}
\label{eq:multicomponent-relations}
    [\phi_r^{(i)},\phi_s^{(j)*}]
    =
    \delta_{ij}\delta_{r+s,0},
    \qquad
    [\phi_r^{(i)},\phi_s^{(j)}]
    =
    [\phi_r^{(i)*},\phi_s^{(j)*}]
    =0.
\end{equation}
The corresponding fields are
\[
    \phi^{(i)}(z)
    =
    \sum_{r\in\mathbb{Z}}\phi_r^{(i)}z^{-r-1},
    \qquad
    \phi^{(i)*}(z)
    =
    \sum_{r\in\mathbb{Z}}\phi_r^{(i)*}z^{-r}.
\]
Define the component currents by
\[
J^{(i)}(z)
:=:\phi^{(i)}(z)\phi^{(i)*}(z):
=\sum_{h\in\mathbb Z}J_h^{(i)}z^{-h-1},
\]
where
$
J_h^{(i)}
=\sum_{r\in\mathbb Z}
:\phi_r^{(i)}\phi_{h-r}^{(i)*}:.
$

The reindexing preserves the vacuum conditions
\[
    \phi_r^{(i)}|0\rangle=0 \quad(r\geq0),
    \qquad
    \phi_r^{(i)*}|0\rangle=0 \quad(r>0).
\]
Under this reindexing, translation of the original mode index by $n$ induces translation of the $i$th component index by $n_i$.

\begin{lem}
\label{lem:multicomponent-omega}
Under the reindexing
\eqref{eq:multicomponent-reindexing}, the operators
$\Omega_k$ and $\Omega_k^{\mathrm{tor}}$ decompose as
\begin{equation*}
    \Omega_k=\sum_{i=1}^{N}\Omega_k^{(i)},
    \qquad
    \Omega_k^{\mathrm{tor}}
    =\sum_{i=1}^{N}\Omega_k^{\mathrm{tor},(i)},
\end{equation*}
where
\[
\begin{aligned}
    \Omega_k^{(i)}
    &=
    \operatorname{Res}_z z^{kn_i}
    \phi^{(i)}(z)\otimes\phi^{(i)*}(z),\\
    \Omega_k^{\mathrm{tor},(i)}
    &=
    \operatorname{Res}_z z^{kn_i}
    \sum_{\mathbf a\in\mathbb Z^d}
    \bigl(\phi^{(i)}(z)V_{\mathbf a}(z^{n_i})\bigr)
    \otimes
    \bigl(\phi^{(i)*}(z)V_{-\mathbf a}(z^{n_i})\bigr).
\end{aligned}
\]
\end{lem}

\begin{proof}
Every integer has a unique expression
$s_i+l+mn$, where $1\leq i\leq N$,
$0\leq l<n_i$, and $m\in\mathbb Z$. Hence
\[
\begin{aligned}
    \Omega_k
    &=
    \sum_{i=1}^{N}\sum_{l=0}^{n_i-1}
    \sum_{m\in\mathbb Z}
    \phi_{s_i+l+mn}
    \otimes
    \phi_{(k-m)n-s_i-l}^*\\
    &=
    \sum_{i=1}^{N}\sum_{l=0}^{n_i-1}
    \sum_{m\in\mathbb Z}
    \phi_{l+mn_i}^{(i)}
    \otimes
    \phi_{(k-m)n_i-l}^{(i)*}\\
    &=
    \sum_{i=1}^{N}\sum_{r\in\mathbb Z}
    \phi_r^{(i)}\otimes\phi_{kn_i-r}^{(i)*}
    =\sum_{i=1}^{N}\Omega_k^{(i)}.
\end{aligned}
\]

Recall the expansion
\[
    \Delta(w)
    =
    \sum_{\mathbf a\in\mathbb Z^d}
    V_{\mathbf a}(w;u')
    V_{-\mathbf a}(w;u'')
    =
    \sum_{q\geq0}f_q(u',u'')w^q.
\]
By definition,
\[
    \Omega_k^{\mathrm{tor}}
    =
    \sum_{q\geq0}f_q(u',u'')\Omega_{k+q},
    \qquad
    \Omega_k^{\mathrm{tor},(i)}
    =
    \sum_{q\geq0}f_q(u',u'')\Omega_{k+q}^{(i)}.
\]
The first decomposition therefore implies
\[
    \Omega_k^{\mathrm{tor}}
    =
    \sum_{q\geq0}f_q(u',u'')
    \sum_{i=1}^{N}\Omega_{k+q}^{(i)}
    =
    \sum_{i=1}^{N}\Omega_k^{\mathrm{tor},(i)}.
\]
\end{proof}

Consequently,
\eqref{eq:bosonic-gd-tensor-identities} and
\eqref{eq:toroidal-tensor-identity} take the
multicomponent forms
\begin{equation}
\label{eq:multicomponent-bilinear-identity}
    \operatorname{Res}_z
    \sum_{i=1}^{N}z^{kn_i}
    \bigl(\phi^{(i)}(z)\tau_{-m}\bigr)
    \otimes
    \bigl(\phi^{(i)*}(z)\tau_\ell\bigr)
    =0
\end{equation}
and
\begin{equation}
\label{eq:multicomponent-toroidal-bilinear-identity}
\begin{aligned}
    \operatorname{Res}_z
    \sum_{i=1}^{N}
    \sum_{\mathbf a\in\mathbb Z^d}z^{kn_i}
    \bigl(
        \phi^{(i)}(z)V_{\mathbf a}(z^{n_i})
        \tau_{-m}^{\mathrm{tor}}
    \bigr)\otimes
    \bigl(
        \phi^{(i)*}(z)V_{-\mathbf a}(z^{n_i})
        \tau_\ell^{\mathrm{tor}}
    \bigr)
    =0,
\end{aligned}
\end{equation}
respectively, for $k,m,\ell\geq0$.

For a fixed partition $[n_1,\ldots,n_N]$,
we refer to \eqref{eq:multicomponent-bilinear-identity} and \eqref{eq:multicomponent-toroidal-bilinear-identity} as the
\emph{multicomponent affine bosonic hierarchy} and the
\emph{multicomponent toroidal bosonic hierarchy}, respectively.

\subsection{The boson--boson correspondence}
\label{subsec:boson-boson-correspondence}

We establish the multicomponent FMS correspondence by embedding
the charged-boson Fock space into the vertex superalgebra $  V_L$
associated with an indefinite lattice $L$ and express the fields
explicitly in bosonic coordinates. Let
\[
    L=\bigoplus_{i=1}^{N}
    \bigl(\mathbb{Z}\alpha_i\oplus\mathbb{Z}\beta_i\bigr)
\]
be the integral lattice with bilinear form
\[
    (\alpha_i|\alpha_j)=\delta_{ij},
    \qquad
    (\beta_i|\beta_j)=-\delta_{ij},
    \qquad
    (\alpha_i|\beta_j)=0.
\]
Regard $\mathfrak{h}=\mathbb{C}\otimes_{\mathbb{Z}}L$
as an abelian Lie algebra, and extend the bilinear
form to $\mathfrak{h}$ by $\mathbb{C}$-bilinearity.
The associated Heisenberg algebra is
\[
    \widehat{\mathfrak{h}}
    =
    \mathfrak{h}\otimes\mathbb{C}[t,t^{-1}]
    \oplus\mathbb{C}\mathbf{k}.
\]
Writing $a_{(r)}=a\otimes t^r$, its bracket is
\[
    [a_{(r)},b_{(s)}]
    =
    r\delta_{r+s,0}(a|b)\mathbf{k},
    \qquad
    [\mathbf{k},\widehat{\mathfrak{h}}]=0.
\]

Choose the normalized bimultiplicative cocycle
$\epsilon:L\times L\to\{\pm1\}$ determined by
\begin{equation}
\label{eq:lattice-cocycle}
\begin{aligned}
    \epsilon(\alpha_i,\alpha_j)
    &=
    \begin{cases}
        1,&i\leq j,\\
        -1,&i>j,
    \end{cases}
    &
    \epsilon(\beta_i,\beta_j)
    &=
    \begin{cases}
        -1,&i\leq j,\\
        1,&i>j,
    \end{cases}\\
    \epsilon(\alpha_i,\beta_j)&=1,
    &
    \epsilon(\beta_j,\alpha_i)&=-1.
\end{aligned}
\end{equation}
Let $\mathbb{C}_{\epsilon}[L]$ be the twisted group
algebra with basis $\{e^\lambda\mid\lambda\in L\}$
and multiplication
\[
    e^\lambda e^\mu
    =
    \epsilon(\lambda,\mu)e^{\lambda+\mu}.
\]

The corresponding lattice vertex superalgebra has
underlying vector space
\[
    V_L
    =
    S\bigl(\mathfrak{h}\otimes
        t^{-1}\mathbb{C}[t^{-1}]\bigr)
    \otimes\mathbb{C}_{\epsilon}[L].
\]
with the  vacuum vector
$
    \mathbf{1}=1\otimes e^0$.  The parity of $u\otimes e^\lambda$ is
$(\lambda|\lambda)\bmod2$, for
$u\in S(\mathfrak{h}_{-})$.

The Heisenberg algebra acts on $V_L$ with
$\mathbf{k}=\operatorname{Id}_{V_L}$. For $r>0$,
the operator $a_{(-r)}$ acts by multiplication on
$S(\mathfrak{h}_{-})$, whereas $a_{(r)}$ acts as the
derivation determined by
\[
    a_{(r)}\bigl(b_{(-s)}\bigr)
    =
    r(a|b)\delta_{r,s},
    \qquad s>0,
\]
and acts trivially on the group-algebra factor.
Explicitly,
\begin{equation}
\label{eq:positive-heisenberg-action}
\begin{aligned}
    a_{(r)}
    \bigl(b_{1(-s_1)}\cdots b_{q(-s_q)}
          \otimes e^\lambda\bigr)=
    \sum_{j=1}^{q}
    r(a|b_j)\delta_{r,s_j}
    \left(
        \prod_{\substack{1\leq h\leq q\\h\neq j}}
        b_{h(-s_h)}
    \right)\otimes e^\lambda.
\end{aligned}
\end{equation}
The zero modes act by
\[
    a_{(0)}(u\otimes e^\lambda)=
    (a|\lambda)u\otimes e^\lambda.
\]
For $\lambda\in L$, define
\[
    e^\lambda(u\otimes e^\mu)
    =
    \epsilon(\lambda,\mu)u\otimes e^{\lambda+\mu}.
\]

The state--field correspondence is the linear map
\[
    Y:V_L\longrightarrow
    \operatorname{End}_{\mathbb{C}}(V_L)[[z,z^{-1}]],
    \qquad
    v\longmapsto
    Y(v,z)=\sum_{r\in\mathbb{Z}}v_{(r)}z^{-r-1},
\]
satisfying $Y(v,z)w\in V_L((z))$ for all $v,w\in V_L$.
 For $a\in\mathfrak{h}$, set
\[
    a(z)=\sum_{r\in\mathbb{Z}}a_{(r)}z^{-r-1}.
\]
For $\lambda\in L$, define
\begin{equation}
\label{eq:lattice-exponential-field}
    Y(e^\lambda,z)
    =
    \exp\left(
        \sum_{r>0}\frac{\lambda_{(-r)}}{r}z^r
    \right)
    \exp\left(
        -\sum_{r>0}\frac{\lambda_{(r)}}{r}z^{-r}
    \right)
    e_\lambda z^{\lambda_{(0)}}.
\end{equation}
The space $V_L$ is spanned by vectors
\[
    v=(a_1)_{(-r_1)}\cdots(a_q)_{(-r_q)}e^\lambda,
    \qquad
    a_j\in\mathfrak{h},\quad r_j\geq1,\quad
    \lambda\in L,\quad q\geq0.
\]
For such a vector, set
\begin{equation}
\label{eq:general-state-field}
    Y(v,z)
    =
    :
    \left(
        \prod_{j=1}^{q}
        \frac{\partial_z^{\,r_j-1}a_j(z)}{(r_j-1)!}
    \right)
    Y(e^\lambda,z):
    .
\end{equation}
Normal ordering places negative Heisenberg modes to
the left and nonnegative modes to the right.
The definition extends linearly to $V_L$.

 The operator product expansion is written as
\begin{equation}
\label{eq:vertex-operator-ope}
    Y(u,z)Y(v,w)
    \sim
    \sum_{r\geq0}
    \frac{Y(u_{(r)}v,w)}{(z-w)^{r+1}}.
\end{equation}
Here $\sim$ indicates that terms regular at $z=w$ are omitted.

\begin{prp}[FMS bosonization]
\label{prop:fms-bosonization}
There exists an injective linear map
$\sigma:\mathcal{F}\hookrightarrow V_L$ with
$\sigma(|0\rangle)=\mathbf{1}$ such that
\begin{equation}
\label{eq:fms-lattice-realization}
    \sigma \cdot \phi^{(i)}(z) \cdot\sigma^{-1}
    =
    Y(e^{-\alpha_i-\beta_i},z),\quad
    \sigma \cdot \phi^{(i)*}(z)\cdot\sigma^{-1}=
    Y\bigl((\alpha_i)_{(-1)}
           e^{\alpha_i+\beta_i},z\bigr),
\end{equation}
for every $v\in\mathcal{F}$ and $1\leq i\leq N$.
\end{prp}

\begin{proof}

It suffices to verify the relations for $i\neq j$,
the one-component case being the standard FMS
bosonization. Write $\eta_i=\alpha_i+\beta_i$.
The orthogonality relations
\[
    (\eta_i|\eta_j)
    =(\alpha_i|\eta_j)
    =(\alpha_j|\eta_i)
    =(\alpha_i|\alpha_j)=0
\]
imply that all contractions between the $i$th
and $j$th components vanish. Since
\[
    Y((\alpha_i)_{(-1)}e^{\eta_i},z)
    =:\alpha_i(z)Y(e^{\eta_i},z):,
\]
the operator products satisfy
\[
\begin{aligned}
    Y(e^{-\eta_i},z)Y(e^{-\eta_j},w)&\sim0,\\
    Y(e^{-\eta_i},z)
    Y((\alpha_j)_{(-1)}e^{\eta_j},w)&\sim0,\\
    Y((\alpha_i)_{(-1)}e^{\eta_i},z)
    Y((\alpha_j)_{(-1)}e^{\eta_j},w)&\sim0.
\end{aligned}
\]
Thus the modes commute between distinct components.

The vacuum conditions induce a module homomorphism $\sigma:\mathcal{F}\to V_L$ with $\sigma(|0\rangle)=\mathbf{1}$. Every nonzero vector in $\mathcal{F}$ is a finite linear combination of monomials in the creation operators applied to $|0\rangle$. By the canonical commutation relations, a suitable product of annihilation operators maps such a vector to a nonzero multiple of $|0\rangle$. Thus any nonzero kernel of $\sigma$ would contain $|0\rangle$, contradicting $\sigma(|0\rangle)=\mathbf{1}\neq0$. Hence $\sigma$ is injective.
\end{proof}
Introduce the coordinates
\[
    p_i=e^{\alpha_i+\beta_i},
    \qquad
    x_r^{(i)}=\frac{(\alpha_i)_{(-r)}}{r},
    \qquad
    y_r^{(i)}=\frac{(\beta_i)_{(-r)}}{r},
    \qquad r\geq1.
\]
In these coordinates, $\sigma$ takes values in
\[
    \mathcal B_N
    =
    \mathbb C[p_1^{\pm1},\ldots,p_N^{\pm1}]
    \otimes
    \mathbb C[x_r^{(i)},y_r^{(i)}
      \mid r\geq1,\ 1\leq i\leq N],
\]
with $\sigma(|0\rangle)=1$.

The relations
\begin{eqnarray*}
  &&[(\alpha_i)_{(m)},(\alpha_j)_{(n)}]=-   [(\beta_i)_{(m)},(\beta_j)_{(n)}]=m\delta_{ij}\delta_{m+n,0}\operatorname{Id},\\
    &&[(\alpha_i)_{(m)},(\beta_j)_{(n)}]=0, \qquad [(\alpha_i)_{(0)},p_j]=-[(\beta_i)_{(0)},p_j]=\delta_{ij}p_j,
\end{eqnarray*}
yield the following action on $\mathcal B_N$ for $r>0$:
\[
\begin{aligned}
    (\alpha_i)_{(r)}&=\partial_{x_r^{(i)}},
    &\qquad
    (\alpha_i)_{(-r)}&=r x_r^{(i)},&\qquad (\alpha_i)_{(0)}&=p_i\partial_{p_i}\\
    (\beta_i)_{(r)}&=-\partial_{y_r^{(i)}},
    &\qquad
    (\beta_i)_{(-r)}&=r y_r^{(i)},
    &\qquad
    (\beta_i)_{(0)}&=-p_i\partial_{p_i}.
\end{aligned}
\]
Substituting into \eqref{eq:fms-lattice-realization}
gives
\begin{equation}
\label{eq:fms-differential-realization}
\begin{aligned}
    \phi^{(i)}(z)
    ={}&
    p_i^{-1}
    \exp\left(
        -\sum_{r\geq1}(x_r^{(i)}+y_r^{(i)})z^r
    \right)
    \exp\left(
        \sum_{r\geq1}\frac{z^{-r}}{r}
        \bigl(\partial_{x_r^{(i)}}
              -\partial_{y_r^{(i)}}\bigr)
    \right),\\[2mm]
    \phi^{(i)*}(z)
    ={}&
    p_i
    \exp\left(
        \sum_{r\geq1}(x_r^{(i)}+y_r^{(i)})z^r
    \right)
    \left(
        \sum_{r\geq1}r x_r^{(i)}z^{r-1}
        +\sum_{r\geq1}\partial_{x_r^{(i)}}z^{-r-1}
        +p_i\partial_{p_i}z^{-1}
    \right)\\
    &\times
    \exp\left(
        -\sum_{r\geq1}\frac{z^{-r}}{r}
        \bigl(\partial_{x_r^{(i)}}
              -\partial_{y_r^{(i)}}\bigr)
    \right).
\end{aligned}
\end{equation}
All operators act from right to left.

Under the FMS correspondence, the affine orbit vectors
$\tau_j$ with $|j|\le n$ satisfy the following
reduction of the time variables.

\begin{thm}
\label{thm:affine-time-reduction}
For the partition $n=n_1+\cdots+n_N$, set
\[
\begin{aligned}
\mathcal B_{\boldsymbol n}^{\mathrm{red}}
={}&
\mathbb C[p_1^{\pm1},\ldots,p_N^{\pm1}]
\otimes
\mathbb C[x_r^{(i)}\mid r\ge1,\ 1\le i\le N]
\\
&\otimes
\mathbb C[y_r^{(i)}
\mid r\ge1,\ 1\le i\le N,\ n_i\nmid r]
\\
&\otimes
\mathbb C[
y_{kn_i}^{(i)}-y_{kn_N}^{(N)}
\mid k\ge1,\ 1\le i<N].
\end{aligned}
\]
Then, for every $|j|\le n$, the orbit vector
$\tau_j=G(\boldsymbol\epsilon)|j\rangle$ satisfies
\[
\sigma(\tau_j)\in
\mathcal B_{\boldsymbol n}^{\mathrm{red}}
[[\boldsymbol\epsilon]].
\]
Equivalently, each charge coefficient satisfies
\[
\sum_{i=1}^{N}
\frac{\partial\tau_{\boldsymbol\gamma}}
     {\partial y_{kn_i}^{(i)}}=0,
\qquad k\ge1.
\]
\end{thm}

\begin{proof}
Recall that the orbit vectors are defined by
\[
G(\boldsymbol\epsilon)
=\prod_{a=1}^{r}\exp\!\bigl(\epsilon_a\rho_n(X_a)\bigr),
\qquad
X_a\in\widehat{\mathfrak{sl}}_n,
\qquad
\tau_j=G(\boldsymbol\epsilon)|j\rangle.
\]

For $k\ge1$, set
$\mathscr D_k=\sum_i\partial_{y_{kn_i}^{(i)}}$.
Component relabelling and the FMS current identity give
\[
J_{kn}=\sum_iJ_{kn_i}^{(i)},
\qquad
\sigma J^{(i)}(z)\sigma^{-1}=-\beta_i(z),
\]
and hence
$\sigma J_{kn}\sigma^{-1}=\mathscr D_k$.

Set $\Lambda_{kn}=\sum_aE_{a,a+kn}$.
For $B=\iota_n(X\otimes s^\ell)$,
$X\in\mathfrak{sl}_n$, periodicity gives
$[\Lambda_{kn},B]_0=0$, while
\[
\omega(\Lambda_{kn},B)
=k\delta_{\ell,-k}\operatorname{tr}X=0.
\]
Since $\rho_\infty(\Lambda_{kn})=-J_{kn}$,
$J_{kn}$ commutes with every $\rho_n(X_a)$,
and therefore with each exponential factor of $G(\boldsymbol\epsilon)$.

The relations
$[J_m,\phi_a]=-\phi_{a+m}$ and
$[J_m,\phi_a^*]=\phi_{a+m}^*$
together with the vacuum conditions imply
$J_m|j\rangle=0$ for $m>0$ and $m\ge|j|$.
Thus, for $|j|\le n$,
\[
\mathscr D_k\sigma(\tau_j)
=\sigma\bigl(J_{kn}G|j\rangle\bigr)
=\sigma\bigl(GJ_{kn}|j\rangle\bigr)=0.
\]
For each $k$, use $y_{kn_N}^{(N)}$ and the differences
$y_{kn_i}^{(i)}-y_{kn_N}^{(N)}$ as coordinates.
Then $\mathscr D_k$ differentiates only the former,
so its common kernel with all other $\mathscr D_\ell$
on $\mathcal B_N$ is
$\mathcal B_{\boldsymbol n}^{\mathrm{red}}$.
Applying this coefficientwise in $\boldsymbol\epsilon$
proves the claimed inclusion.
\end{proof}

\begin{remark}
For $|j|>n$, we have $J_n|j\rangle\neq0$, so
$\sigma(\tau_j)\notin
\mathcal B_{\boldsymbol n}^{\mathrm{red}}
[[\boldsymbol\epsilon]]$.
\end{remark}

\section{The integrable hierarchies related to the bosonic realizations}
In this section, we derive the Hirota bilinear equations of the
multicomponent affine bosonic hierarchy and study explicit examples.
We then derive the Hirota bilinear equations of the multicomponent
toroidal bosonic hierarchy, which involve additional toroidal time
variables, and present corresponding examples. Finally, we construct
explicit tau-function solutions from selected affine and toroidal
group orbits

\subsection{The multicomponent affine bosonic hierarchy}
We derive the Hirota bilinear equations for the  multicomponent affine bosonic hierarchy by expanding the bosonized bilinear identity in the charge variables and expressing the resulting residue identities in terms of Hirota derivatives.

Let $e_i$ denote the $i$th standard basis vector
of $\mathbb Z^N$.
Write the bosonized tau functions as
\[
    \sigma(\tau_\ell)
    =
    \sum_{|\boldsymbol{\gamma}|=\ell}
    \mathbf{p^{\boldsymbol{\gamma}}}\tau_{\boldsymbol{\gamma}}(\boldsymbol{x},\boldsymbol{y}),
\]
where $\boldsymbol{x}=(\boldsymbol{x}^{(1)},\cdots, \boldsymbol{x}^{(N)})$ with  $ \boldsymbol{x}^{(i)}=( x_1^{(i)},x_2^{(i)}\cdots)$,  $\boldsymbol{y}=(\boldsymbol{y}^{(1)},\cdots, \boldsymbol{y}^{(N)})$ with  $ \boldsymbol{y}^{(i)}=( y_1^{(i)},y_2^{(i)}\cdots)$, $\boldsymbol{\gamma}=(\gamma_1,\cdots,\gamma_N)$, $|\boldsymbol{\gamma}|=\sum\limits_{i=1}^{N}\gamma_i$ and $\mathbf{p^\gamma}=\prod\limits_{i=1}^{N}p_i^{\gamma_i}$.

We call the coefficient functions
$\tau_{\boldsymbol\gamma}(\boldsymbol x,\boldsymbol y)$
the scalar tau functions.
They depend on the continuous time variables
$(\boldsymbol x,\boldsymbol y)$ and are indexed by
the discrete component charges
$\boldsymbol\gamma\in\mathbb Z^N$.
For fixed total charge $\ell$, the constraint
$\gamma_1+\cdots+\gamma_N=\ell$ leaves $N-1$
independent discrete indices.
\begin{remark}
For the partition $(1,\ldots,1)$, we have $N=n$.
Consider the affine tau vector
$\tau_0=G(\boldsymbol\epsilon)|0\rangle$.
Its scalar coefficients are indexed by
$\boldsymbol\gamma\in\mathbb Z^n$ with $\sum_i\gamma_i=0$,
as are the vacuum-sector tau functions in \cite{WuYang2025}.
Writing $\tau_{\boldsymbol\gamma}^{\mathrm{WY}}$ for
the latter, the respective diagonal time reductions are
\[
    \sum_{i=1}^{n}
    \frac{\partial\tau_{\boldsymbol\gamma}}
         {\partial y_k^{(i)}}=0,
    \qquad
    \sum_{i=1}^{n}
    \frac{\partial\tau_{\boldsymbol\gamma}^{\mathrm{WY}}}
         {\partial x_k^{(i)}}=0,
    \qquad k\geq1.
\]
The first equality follows from
Theorem~\ref{thm:affine-time-reduction}, and the second
from the affine lattice realization in
\cite[Sections~3.1 and~3.3]{WuYang2025}.
These equations express invariance under simultaneous
translations of the respective component times.

The affine representations have levels $-1$ and $1$,
respectively. The present FMS realization uses a
rank-$2n$ indefinite lattice and two families of time variables,
whereas the affine realization in \cite{WuYang2025}
uses a rank-$n$ positive-definite lattice and one family
of time variables. The analogous charge decompositions
and diagonal time reductions therefore do not by themselves
establish  an equivalence of the two hierarchies.
\end{remark}

\begin{thm}
\label{thm:multicomponent-bosonic-modified-gd}
For $k,m,\ell\geq0$ and
$\boldsymbol{\mu},\boldsymbol{\nu}\in\mathbb Z^N$ satisfying
$|\boldsymbol{\mu}|=m+1$ and $|\boldsymbol{\nu}|=\ell+1$, the tau coefficients
satisfy the following Hirota equation
\begin{equation}
\label{eq:multicomponent-hirota-identity}
\begin{aligned}
0={}&
\sum_{i=1}^{N}\sum_{j,r\geq0}
h_j\bigl(2\boldsymbol{a}^{(i)}+2\boldsymbol{b}^{(i)}\bigr)
\Bigg[
(r-j-kn_i)
\bigl(
    a_{r-j-kn_i}^{(i)}
    +x_{r-j-kn_i}^{(i)}
\bigr)
\\
&\qquad\qquad\qquad\qquad\qquad\qquad
+\frac12
\left(
    D_{x_{kn_i+j-r}^{(i)}}
    +\partial_{x_{kn_i+j-r}^{(i)}}
\right)
+(\nu_i-1)\delta_{r,kn_i+j}
\Bigg]
\\
&\qquad\qquad\times
h_r\bigl(
    -\widehat D_{\boldsymbol{x}^{(i)}}
    +\widehat D_{\boldsymbol{y}^{(i)}}
\bigr)
e^{\sum\limits_{h=1}^{N}\langle a^{(h)},D_{x^{(h)}}\rangle+\langle b^{(h)},D_{y^{(h)}}\rangle    }
\tau_{\boldsymbol{\nu}-e_i}\cdot\tau_{-\boldsymbol{\mu}+e_i},
\end{aligned}
\end{equation}
Here we use the notation
\[ \widehat D_{\boldsymbol{x}^{(i)}}
    =
    \left(
        D_{x_1^{(i)}},
        \frac{D_{x_2^{(i)}}}{2},
        \frac{D_{x_3^{(i)}}}{3},\ldots
    \right)\] with the analogous convention for $\widehat D_{\boldsymbol{y}^{(i)}}$,  $\langle a^{(h)},D_{x^{(h)}}\rangle=\sum\limits_{s\geq1}
        a_s^{(h)}D_{x_s^{(h)}}$.  The
Schur polynomials are defined by
\[\sum\limits_{q\geq0}h_q(\boldsymbol{x})z^q
    =\exp\!\left(\sum\limits_{r\geq1}x_rz^r\right). \]
 Variables and derivatives with nonpositive
subscripts are understood to be zero.
The ordinary derivative $\partial_{x_s^{(i)}}$
acts on the entire bilinear expression to its
right.
\end{thm}
\begin{proof}
Apply $\sigma\otimes\sigma$ to
\eqref{eq:multicomponent-bilinear-identity}.
Extracting the coefficient of
$(\mathbf{p}')^{-\boldsymbol{\mu}}(\mathbf{p}'')^{\boldsymbol{\nu}}$ gives
\begin{equation*}
    \operatorname{Res}_z
    \sum_{i=1}^{N}z^{kn_i}
    B_i(z)
    \bigl(
        \tau_{-\boldsymbol{\mu}+e_i}(x',y')
        \tau_{\boldsymbol{\nu}-e_i}(x'',y'')
    \bigr)=0,
\end{equation*}
where
\begin{equation}
\label{Bi}
\begin{aligned}
B_i(z)={}&
e^{\sum\limits_{s\geq1}
    (x_s^{\prime\prime(i)}+y_s^{\prime\prime(i)}
     -x_s^{\prime(i)}-y_s^{\prime(i)})z^s}
\left[
    \sum_{s\geq1}s x_s^{\prime\prime(i)}z^{s-1}
    +\sum_{s\geq1}
      \partial_{x_s^{\prime\prime(i)}}z^{-s-1}
    +(\nu_i-1)z^{-1}
\right]
\\
&\times
\exp\left(
    \sum_{s\geq1}\frac{z^{-s}}{s}
    \left(
        \partial_{x_s^{\prime(i)}}
        -\partial_{y_s^{\prime(i)}}
        -\partial_{x_s^{\prime\prime(i)}}
        +\partial_{y_s^{\prime\prime(i)}}
    \right)
\right).
\end{aligned}
\end{equation}
Set $\boldsymbol{x}'=\boldsymbol{x}-\boldsymbol{a}$, $\boldsymbol{x}''=\boldsymbol{x}+\boldsymbol{a}$, $\boldsymbol{y}'=\boldsymbol{y}-\boldsymbol{b}$, and $\boldsymbol{y}''=\boldsymbol{y}+\boldsymbol{b}$.
Expressing the derivatives in Hirota form,
with the factors ordered as
$\tau_{\boldsymbol{\nu}-e_i}\cdot\tau_{-\boldsymbol{\mu}+e_i}$,
and expanding the exponentials, the coefficient
of $z^{-1}$ gives
\eqref{eq:multicomponent-hirota-identity}.
\end{proof}

\subsection{Examples of the multicomponent affine bosonic hierarchy}
\label{subsec:examples-affine-hierarchy}

We extracted low-order coefficients from the multicomponent Hirota equation and studied their one- and two-component specializations under reductions in the time variables. The cylindrical KdV equation was obtained as an explicit example. For $i=1,\ldots,N$, set $
q_i:=kn_i. $
Define the operator
\begin{equation*}
\mathcal C_i^{[k]}:=
\sum_{h\geq1}
\left[
h x_h^{(i)}H_{q_i+h}^{(i)}
+\frac12
\left(
D_{x_h^{(i)}}+\partial_{x_h^{(i)}}
\right)
H_{q_i-h}^{(i)}
\right]
+(\nu_i-1)H_{q_i}^{(i)}.
\end{equation*}
where $H_r^{(i)}:=h_r(Q_i)$ with $Q_i:=
-\widehat D_{\boldsymbol{x}^{(i)}}
+\widehat D_{\boldsymbol{y}^{(i)}}$.

Hence  the constant coefficient and the coefficients
of $a_1^{(s)}$ and $b_1^{(s)}$ for $s\in\{1,\ldots,N\}$ are shown below
\begin{align*}
\sum_{i=1}^{N}
\mathcal C^{[k]}_i\,\tau_{\boldsymbol{\nu}-e_i}\cdot \tau_{-\boldsymbol{\mu}+e_i}&=0,
\end{align*}
and
\begin{align*}
0={}
\sum_{i=1}^{N}
\mathcal C^{[k]}_iD_{x_1^{(s)}}\tau_{\boldsymbol{\nu}-e_i}\cdot \tau_{-\boldsymbol{\mu}+e_i}+
\Bigg[
2\sum_{h\geq1}
h x_h^{(s)}H_{q_s+h+1}^{(s)}
&+
\sum_{h\geq1}
\left(
D_{x_h^{(s)}}+\partial_{x_h^{(s)}}
\right)
H_{q_s+1-h}^{(s)}\\
&
+(2\nu_s-1)H_{q_s+1}^{(s)}
\Bigg]\tau_{\boldsymbol{\nu}-e_s}\cdot \tau_{-\boldsymbol{\mu}+e_s},\\
0={}
\sum_{i=1}^{N}
\mathcal C^{[k]}_iD_{y_1^{(s)}}\tau_{\boldsymbol{\nu}-e_i}\cdot \tau_{-\boldsymbol{\mu}+e_i}+
\Bigg[
2\sum_{h\geq1}
h x_h^{(s)}H_{q_s+h+1}^{(s)}
&+
\sum_{h\geq1}
\left(
D_{x_h^{(s)}}+\partial_{x_h^{(s)}}
\right)
H_{q_s+1-h}^{(s)}\\
&
+2(\nu_s-1)H_{q_s+1}^{(s)}
\Bigg]\tau_{\boldsymbol{\nu}-e_s}\cdot \tau_{-\boldsymbol{\mu}+e_s}.
\end{align*}

\begin{example}
 Let $N=1$, $n=2$, $\mu=1$, and $\nu=2$.
Assume that the relevant tau functions depend only on
$x=x_1$ and $y=y_1$, and set
\[
    x_j=y_j=0\qquad(j\geq2).
\]
\begin{description}
    \item [For $k=0$] the constant, $a_1$ and $b_1$ coefficients give
\begin{align*}
&[x(D_y-D_x)+1]\tau_1\cdot \tau_0=0.\\
&\left[
x(D_y^2-D_xD_y)
+\partial_x-D_x+3D_y
\right]\tau_1\cdot \tau_0=0,\\
&\left[
x(2D_y^2-3D_xD_y+D_x^2)
+\partial_x-D_x+3D_y
\right]\tau_1\cdot \tau_0=0.
\end{align*}
If we write
\[
u=\log\frac{\tau_1}{\tau_0},
\qquad
v=\log(\tau_1\tau_0).
\]
In terms of $u$ and $v$, these equations become
\[
x(u_y-u_x)+1=0,
\]
\[
x\left[
v_{yy}-v_{xy}+u_y(u_y-u_x)
\right]
+v_x-u_x+3u_y=0,
\]
and
\[
x\left[
2v_{yy}-3v_{xy}+v_{xx}
+2u_y^2-3u_xu_y+u_x^2
\right]
+v_x-u_x+3u_y=0.
\]

   \item [For $k=1$] The constant term and the coefficients of $a_1$ and $b_1$ give, respectively
\[
\left[
\frac{x}{6}(D_y-D_x)^3
+\frac12(D_x+\partial_x)(D_y-D_x)
+\frac12(D_y-D_x)^2
\right]\tau_1\cdot \tau_0=0,
\]
\[
\begin{aligned}
&\Bigg[
\left(
\frac{x}{6}(D_y-D_x)^3
+\frac12(D_x+\partial_x)(D_y-D_x)
+\frac12(D_y-D_x)^2
\right)D_x\\
&\qquad
+\frac{x}{12}(D_y-D_x)^4
+\frac12(D_x+\partial_x)(D_y-D_x)^2
+\frac12(D_y-D_x)^3
\Bigg]\tau_1\cdot \tau_0=0,
\end{aligned}
\]
and
\[
\begin{aligned}
&\Bigg[
\left(
\frac{x}{6}(D_y-D_x)^3
+\frac12(D_x+\partial_x)(D_y-D_x)
+\frac12(D_y-D_x)^2
\right)D_y\\
&\qquad
+\frac{x}{12}(D_y-D_x)^4
+\frac12(D_x+\partial_x)(D_y-D_x)^2
+\frac13(D_y-D_x)^3
\Bigg]\tau_1\cdot \tau_0=0.
\end{aligned}
\]
The constant coefficient gives
the third-order equation
\begin{equation*}
\begin{aligned}
0={}&\frac{x}{6}\Bigl[
u_{yyy}-3u_{xyy}+3u_{xxy}-u_{xxx}
+3(u_y-u_x)(v_{yy}-2v_{xy}+v_{xx})
+(u_y-u_x)^3
\Bigr]\\
&+\frac12\Bigl[
v_{yy}-v_{xy}
+u_{xy}-u_{xx}
+(v_x+u_y)(u_y-u_x)
\Bigr].
\end{aligned}
\end{equation*}
\end{description}

\end{example}

\begin{example}
\label{ex:affine-cylindrical-kdv}
Let
\[
    N=1,\qquad n=2,\qquad k=0,\qquad \mu=\nu=1.
\]
Assume that $\tau_0$ depends only on
$x=x_1$, $z=x_2$, and $t=x_3$, and set
\[
    x_j=0\quad(j\geq4),\qquad
    y_j=0\quad(j\geq1).
\]
The constant coefficient and the coefficients of $a_1$
and $b_1$ give, respectively,
\begin{align}
&\left(
    zD_x^2+\frac{3t}{2}D_xD_z
 \right)\tau_0\cdot\tau_0=0,
\label{eq:three-times-constant-hirota}\\
&\left[
    zD_xD_z+
    t\left(-\frac14D_x^4+D_xD_t+\frac34D_z^2\right)
    +\partial_x
 \right]\tau_0\cdot\tau_0=0,
\label{eq:three-times-a1-hirota}\\
&\left[
    xD_x^2+2zD_xD_z+
    t\left(\frac14D_x^4+2D_xD_t+\frac34D_z^2\right)
    +\partial_x
 \right]\tau_0\cdot\tau_0=0.
\label{eq:three-times-b1-hirota}
\end{align}

Where $\tau_0\ne0$ and $t\ne0$, set
\[
    u=2(\log\tau_0)_{xx},\qquad
    \xi=x-\frac{z^2}{3t}.
\]
The constant coefficient implies $u(x,z,t)=f(\xi,t)$.
The $a_1$ equation then gives the cylindrical KdV equation
\begin{equation}
\label{eq:cylindrical-kdv}
    4f_t-f_{\xi\xi\xi}-6ff_\xi+\frac{2}{t}f=0.
\end{equation}
Subtracting \eqref{eq:three-times-a1-hirota} from
\eqref{eq:three-times-b1-hirota}, dividing by $2\tau_0^2$,
and differentiating with respect to $x$ gives
\[
2tf_t+tf_{\xi\xi\xi}+6tff_\xi+2\xi f_\xi+2f=0.
\]
Combining this equation with \eqref{eq:cylindrical-kdv}
yields the similarity constraint
\begin{equation}
\label{eq:ckdv-similarity-constraint}
    3tf_t+\xi f_\xi+2f=0,
\end{equation}
which implies
\[
    f(\xi,t)=t^{-2/3}F(\eta),
    \qquad \eta=\xi t^{-1/3}.
\]
Substitution into \eqref{eq:cylindrical-kdv} yields
\[
    F'''+6FF'+\frac43\eta F'+\frac23F=0,
\]
where primes denote derivatives with respect to $\eta$.

With $\zeta=c\eta$, $F(\eta)=-c^2W(\zeta)$, and
$c=(2/3)^{1/3}$, a first integral is
\begin{equation}
    WW''=\frac12(W')^2+2W^3-\zeta W^2-\frac12\beta^2,\label{eq:painleve-xxxiv-third-order}
\end{equation}
which is Painlev\'e XXXIV\cite{Ince1956}, with constant $\beta$ and
primes now denoting derivatives with respect to $\zeta$.

\end{example}

\begin{remark}
The similarity reduction used here agrees, at the level
of differential equations, with the similarity reduction
of the Drinfeld--Sokolov hierarchy in the KdV case
considered in \cite[Example~5.2(ii)]{LiuWuZhang2022}.
For $t\neq0$,
the change of variables
\[
    t_1=\frac{\xi}{\sqrt t},\qquad
    t_3=\frac23-\frac{2}{\sqrt t},\qquad
    f(\xi,t)=\frac1t u(t_1,t_3)-\frac{\xi}{3t}
\]
transforms \eqref{eq:cylindrical-kdv} and
\eqref{eq:ckdv-similarity-constraint}, respectively, into
\[
    4u_{t_3}-u_{t_1t_1t_1}-6uu_{t_1}=0,
    \qquad
    t_1u_{t_1}+(3t_3-2)u_{t_3}+2u=0.
\]

To make the correspondence explicit, the similarity equation (5.6) in \cite{LiuWuZhang2022}, with
$\boldsymbol s=\boldsymbol s_0$, reads
\[
    \sum_{p=1,3,5,\ldots}
    \left(\frac p2t_p-\delta_{p3}\right)
    \frac{\partial\log\tau^{\boldsymbol s_0}}{\partial t_p}
    +C^{\boldsymbol s_0}=0.
\]
Using $u=2\partial_{t_1}^2\log\tau^{\boldsymbol s_0}$,
differentiation twice with respect to $t_1$ gives
\[
    \sum_{p=1,3,5,\ldots}
    \left(\frac p2t_p-\delta_{p3}\right)u_{t_p}+u=0.
\]
Restricting to $t_5=t_7=\cdots=0$ and multiplying by $2$
yields the second equation above; $u(t_1,t_3)$ denotes
the restriction of their function $u$ to this time
subspace.

Thus the change of variables identifies both the
evolution equation and the similarity constraint.
The two pairs of differential equations are locally
equivalent, explaining their common reduction to
Painlev\'e XXXIV.
\end{remark}

\begin{example}
\label{ex:affine-two-component-first-times}
Let
\[
N=2,\qquad [n_1,n_2]=[1,1],\qquad k=0,\qquad
\boldsymbol\mu=\boldsymbol\nu=(1,1).
\]
Assume that the relevant tau coefficients are independent
of all higher affine times, and specialize
\[
x_j^{(i)}=y_j^{(i)}=0
\qquad(j\ge2,\ i=1,2).
\]
By Theorem~\ref{thm:affine-time-reduction},
\[
\left(
\partial_{y_1^{(1)}}+\partial_{y_1^{(2)}}
\right)\tau_{\pm e_i}=0.
\]
We therefore regard $\tau_{\pm e_i}$ as functions of
\[
x=x_1^{(1)},\qquad z=x_1^{(2)},\qquad
\eta=y_1^{(1)}-y_1^{(2)}.
\]
On these coefficients,
$\partial_{y_1^{(1)}}=\partial_\eta$ and
$\partial_{y_1^{(2)}}=-\partial_\eta$.

The constant coefficient gives
\[
x(D_\eta-D_x)\tau_{e_2}\cdot\tau_{-e_2}
-z(D_\eta+D_z)\tau_{e_1}\cdot\tau_{-e_1}=0.
\]
The coefficients of $a_1^{(1)}$, $b_1^{(1)}$,
$a_1^{(2)}$, and $b_1^{(2)}$ give, respectively,
\begin{align*}
0={}&
\left[
x(D_\eta^2-D_xD_\eta)+D_\eta+\partial_x
\right]\tau_{e_2}\cdot\tau_{-e_2}-z(D_\eta+D_z)D_x
\tau_{e_1}\cdot\tau_{-e_1},
\\
0={}&
\left[
x(2D_\eta^2-3D_xD_\eta+D_x^2)
+D_x+\partial_x
\right]\tau_{e_2}\cdot\tau_{-e_2}
-z(D_\eta+D_z)D_\eta
\tau_{e_1}\cdot\tau_{-e_1},
\\
0={}&
x(D_\eta-D_x)D_z
\tau_{e_2}\cdot\tau_{-e_2}
+\left[
z(D_\eta^2+D_zD_\eta)-D_\eta+\partial_z
\right]\tau_{e_1}\cdot\tau_{-e_1},
\\
0={}&
-x(D_\eta-D_x)D_\eta
\tau_{e_2}\cdot\tau_{-e_2}
+\left[
z(2D_\eta^2+3D_zD_\eta+D_z^2)
+D_z+\partial_z
\right]\tau_{e_1}\cdot\tau_{-e_1}.
\end{align*}
Here $\partial_x$ and $\partial_z$ differentiate the
corresponding products in the ordinary sense.

Where $\tau_{e_i}\tau_{-e_i}\ne0$, set
\[
u_i=\log\frac{\tau_{e_i}}{\tau_{-e_i}},
\qquad
v_i=\log(\tau_{e_i}\tau_{-e_i}),
\qquad i=1,2.
\]
The constant coefficient becomes
\[
x e^{v_2}(u_{2,\eta}-u_{2,x})
-z e^{v_1}(u_{1,\eta}+u_{1,z})=0.
\]
The remaining equations become
\begin{align*}
0={}&
e^{v_2}\Bigl\{
x\bigl[
v_{2,\eta\eta}-v_{2,x\eta}
+u_{2,\eta}(u_{2,\eta}-u_{2,x})
\bigr]
+u_{2,\eta}+v_{2,x}
\Bigr\}
\\
&-z e^{v_1}\Bigl[
v_{1,x\eta}+v_{1,xz}
+u_{1,x}(u_{1,\eta}+u_{1,z})
\Bigr],
\\[1mm]
0={}&
e^{v_2}\Bigl\{
x\bigl[
2v_{2,\eta\eta}-3v_{2,x\eta}+v_{2,xx}
+(u_{2,\eta}-u_{2,x})(2u_{2,\eta}-u_{2,x})
\bigr]
+u_{2,x}+v_{2,x}
\Bigr\}
\\
&-z e^{v_1}\Bigl[
v_{1,\eta\eta}+v_{1,\eta z}
+u_{1,\eta}(u_{1,\eta}+u_{1,z})
\Bigr],
\\[1mm]
0={}&
x e^{v_2}\Bigl[
v_{2,z\eta}-v_{2,zx}
+u_{2,z}(u_{2,\eta}-u_{2,x})
\Bigr]
\\
&+e^{v_1}\Bigl\{
z\bigl[
v_{1,\eta\eta}+v_{1,z\eta}
+u_{1,\eta}(u_{1,\eta}+u_{1,z})
\bigr]
-u_{1,\eta}+v_{1,z}
\Bigr\},
\\[1mm]
0={}&
-x e^{v_2}\Bigl[
v_{2,\eta\eta}-v_{2,x\eta}
+u_{2,\eta}(u_{2,\eta}-u_{2,x})
\Bigr]
\\
&+e^{v_1}\Bigl\{
z\bigl[
2v_{1,\eta\eta}+3v_{1,z\eta}+v_{1,zz}
+(u_{1,\eta}+u_{1,z})(2u_{1,\eta}+u_{1,z})
\bigr]
+u_{1,z}+v_{1,z}
\Bigr\}.
\end{align*}
\end{example}

\subsection{The multicomponent toroidal bosonic hierarchy}\label{multi-toroidal}

We derive the Hirota bilinear equations of the multicomponent
toroidal bosonic hierarchy from the bosonized form of
\eqref{eq:multicomponent-toroidal-bilinear-identity}.
Its terms independent of the toroidal auxiliary parameters
recover the affine bilinear identities, while the remaining
terms yield additional differential relations in the toroidal
variables.

Extend $\sigma$ to $\mathcal F^{\mathrm{tor}}$
by the identity on $\mathcal U_d$, and write
\[
    \sigma(\tau_m^{\mathrm{tor}})
    =
    \sum_{|\boldsymbol{\gamma}|=m}
   \boldsymbol{p^\gamma}\tau_{\boldsymbol{\gamma}}(\boldsymbol{x},\boldsymbol{y},\boldsymbol{u}),
    \qquad m\in\mathbb Z,
\]
where $\boldsymbol{u}=(u_s^{(a)}
       \mid 1\leq a\leq d,\ s\geq0).$ The scalar tau functions $\tau_{\boldsymbol{\gamma}}$ depend on the continuous
time variables $(\boldsymbol x,\boldsymbol y,\boldsymbol u)$
and carry the same discrete charge indices as in
the affine case.

The time reduction in
Theorem~\ref{thm:affine-time-reduction}
also holds for the toroidal orbit vectors.
Indeed, \eqref{eq:toroidal-current-realization} gives
\[
[J_{kn}\otimes1,\,
 \rho^{\mathrm{tor}}(X\otimes s^pt^{\boldsymbol r})]=0,
\]
since $J_{kn}$ commutes with every affine mode.
Together with $J_{kn}|j\rangle=0$ for $|j|\le n$,
this implies
\[
\sum_{i=1}^{N}
\partial_{y_{kn_i}^{(i)}}\tau_{\boldsymbol\gamma}
(\boldsymbol x,\boldsymbol y,\boldsymbol u)=0,
\qquad k\ge1,\quad
|\boldsymbol\gamma|=j,\quad |j|\le n.
\]

For each $1\leq a\leq d$, introduce auxiliary
parameters
$c^{(a)}=(c_1^{(a)},c_2^{(a)},\ldots)$.
The polynomials involving the additional
Hirota derivatives are defined by
\begin{align*}
    &\sum_{q\geq0}
    h_q\left(
        \left(
            \sum_{a=1}^{d}c_s^{(a)}D_{u_0^{(a)}}
        \right)_{s\geq1}
    \right)w^q=
    \exp\left(
        \sum_{s\geq1}\sum_{a=1}^{d}
        c_s^{(a)}D_{u_0^{(a)}}w^s
    \right).
\end{align*}
\begin{lem}\cite{Billig1999,Iohara2000}\label{importationlemma}
Let $J$ be a finite set and $P_j(r) = \sum\limits_{n\geq 0}
r^n P_{j,n}$, where $j\in J$ and $P_{j,n} \in {\rm Diff}(w, y_1, y_2, \ldots)$
are differential operators that may depend on
${ \pa\over \pa w}$ but not on $w$. Suppose that for every
$h_j (w, \mathbf{y}) = \sum\limits_{i=1}^N e^{r_i w}
f_i (\mathbf{y}) \in \mathbb{C}[e^{\pm w}]
\otimes \mathbb{C}[y_1, y_2, \ldots]$ we have $\sum_{j\in J}P_{j,n} h_j(w, \mathbf{y}) = 0$
for all but finitely many $n$.
If
$ \sum_{j\in J}\sum\limits_{r\in \mathbb{Z}} e^{arw} P_j(r) g_j(w, \mathbf{y}) = 0, $
for some $g_j(w, \mathbf{y}) \in \mathbb{C}[e^{\pm w}] \otimes
\mathbb{C}[y_1, y_2, \ldots]$, then
$$ \sum_{j\in J}P_j\left(\frac{1}{a}(\kappa- {\pa\over \pa w}) \right) g_j(w,\mathbf{ y})
 \bigg|_{w=0} = 0
\hbox{\hskip 1.5cm \it as a polynomial in \ } \kappa,$$
where $\kappa$ are indeterminates.
\end{lem}

\begin{thm}
\label{thm:toroidal-hirota}
For $k,m,\ell\geq0$ and
$\boldsymbol{\mu},\boldsymbol{\nu}\in\mathbb Z^N$ satisfying
$|\boldsymbol{\mu}|=m+1$ and $|\boldsymbol{\nu}|=\ell+1$, the tau
coefficients satisfy
\begin{equation}
\label{eq:toroidal-hirota}
\begin{aligned}
0={}&
\sum_{i=1}^{N}\sum_{j,r,q\geq0}
h_j(2\boldsymbol{a}^{(i)}+2\boldsymbol{b}^{(i)})
\Bigg[
    \bigl(r-j-(k+q)n_i\bigr)
    \bigl(
        x_{r-j-(k+q)n_i}^{(i)}
        +a_{r-j-(k+q)n_i}^{(i)}
    \bigr)
\\
&\qquad\qquad
    +\frac12
    \left(
        D_{x_{(k+q)n_i+j-r}^{(i)}}
        +\partial_{x_{(k+q)n_i+j-r}^{(i)}}
    \right)
    +(\nu_i-1)\delta_{r,(k+q)n_i+j}
\Bigg]h_r(-\widehat D_{\boldsymbol{x}^{(i)}}+\widehat D_{\boldsymbol{y}^{(i)}})
\\
&\times
h_q\left(
        \sum_{a=1}^{d}c^{(a)}D_{u_0^{(a)}}
\right)e^{\sum\limits_{h=1}^{N}\langle a^{(h)},D_{x^{(h)}}\rangle+\langle b^{(h)},D_{y^{(h)}}\rangle    -\sum\limits_{a=1}^{d}\langle c^{(a)},D_{u^{(a)}}\rangle}
\tau_{\boldsymbol{\nu}-e_i}(\boldsymbol{x},\boldsymbol{y},\boldsymbol{u})\cdot\tau_{-\boldsymbol{\mu}+e_i}(\boldsymbol{x},\boldsymbol{y},\boldsymbol{u}).
\end{aligned}
\end{equation}
Here $ \widehat D_{\boldsymbol{x}^{(i)}}
    =
    \left(
        D_{x_1^{(i)}},
        \frac12D_{x_2^{(i)}},
        \frac13D_{x_3^{(i)}},\ldots
    \right)$
with the analogous convention for
$\widehat D_{y^{(i)}}$. The ordinary derivatives
$\partial_{x_s^{(i)}}$ act on the entire
bilinear expression to their right.
\end{thm}
\begin{proof}
Applying $\sigma\otimes\sigma$ to
\eqref{eq:multicomponent-toroidal-bilinear-identity}
and extracting $(p')^{-\mu}(p'')^\nu$ gives
\[
\begin{aligned}
0={}&\sum_{\boldsymbol{m}\in\mathbb Z^d}\operatorname{Res}_z
\sum_{i=1}^{N}z^{kn_i}
V_{\boldsymbol{m}}(z^{n_i};\boldsymbol{u}')
V_{-\boldsymbol{m}}(z^{n_i};\boldsymbol{u}'')
 B_i(z)
    \bigl(
        \tau_{-\boldsymbol{\mu}+e_i}(\boldsymbol{x}',\boldsymbol{y}',\boldsymbol{u}')
        \tau_{\boldsymbol{\nu}-e_i}(\boldsymbol{x}'',\boldsymbol{y}'',\boldsymbol{u}'')
    \bigr),
\end{aligned}
\]
where $B_i(z)$ is defined in
\eqref{Bi}.

Set
\[
\begin{aligned}
u_0^{\prime(a)}&=u_0^{(a)}+w_a,
&\qquad
u_0^{\prime\prime(a)}&=u_0^{(a)}-w_a,\\
u_s^{\prime(a)}&=u_s^{(a)}+c_s^{(a)},
&\qquad
u_s^{\prime\prime(a)}&=u_s^{(a)}-c_s^{(a)},
\qquad s\geq1.
\end{aligned}
\]
Then
\[
    V_{\boldsymbol{m}}(z^{n_i};\boldsymbol{u}')
    V_{-\boldsymbol{m}}(z^{n_i};\boldsymbol{u}'')
    =
    e^{2\sum\limits_{a=1}^{d} m_aw_a}
    \exp\left(
        2\sum_{s\geq1}\sum_{a=1}^{d}
        m_ac_s^{(a)}z^{sn_i}
    \right).
\]
Since $B_i(z)$ acts only on $\boldsymbol{x},\boldsymbol{y}$, applying
Lemma~\ref{importationlemma} successively
in $w_1,\ldots,w_d$, with $a=2$ and
$\boldsymbol\kappa=0$, replaces
$m_a$ by $-\frac12\partial_{w_a}$ and
evaluates the result at $w=0$.
The resulting translations give
\[
\begin{aligned}
0={}&
\operatorname{Res}_z
\sum_{i=1}^{N}z^{kn_i}B_i(z)
\Bigl(
    \tau_{-\boldsymbol\mu+e_i}
    \bigl(\boldsymbol{x}',\boldsymbol{y}',\boldsymbol{u_0}-\xi(\boldsymbol{c},z^{n_i}),\boldsymbol{u}+\boldsymbol{c}
    \bigr)
\\
&\hspace{30mm}\times
    \tau_{\boldsymbol\nu-e_i}
    \bigl(\boldsymbol{x}'',\boldsymbol{y}'',\boldsymbol{u_0}+\xi(\boldsymbol{c},z^{n_i}),\boldsymbol{u}-\boldsymbol{c}
    \bigr)
\Bigr).
\end{aligned}
\]
where $\boldsymbol{u_0}=(u_0^{(1)},\cdots,u_0^{(d)})$, $\boldsymbol{u}=(\boldsymbol{u}^{(1)},\cdots,\boldsymbol{u}^{(d)})$ with $\boldsymbol{u}^{(i)}=(u_1^{(i)},\cdots)$, and $\boldsymbol{c}=(\boldsymbol{c}^{(1)},\cdots,\boldsymbol{c}^{(d)})$ with $\boldsymbol{c}^{(i)}=(c_1^{(i)},\cdots)$,$
    \xi(\boldsymbol c,w)
    :=\big(\xi(\boldsymbol{c}^{(1)},w), \cdots, \xi(\boldsymbol{c}^{(d)},w)\big).
$

The same change of variables and Hirota expansion
as in the proof of
Theorem~\ref{thm:multicomponent-bosonic-modified-gd}
yield \eqref{eq:toroidal-hirota}.
\end{proof}

\begin{cor}[$\beta$-reduction]
\label{cor:toroidal-beta-reduction}
Suppose that all relevant tau coefficients are independent
of the variables $\boldsymbol y$,
we obtain
\begin{equation*}
\begin{aligned}
0={}&
\sum_{i=1}^{N}\sum_{j,r,q\geq0}
h_j(2\boldsymbol a^{(i)})
\Bigg[
    \bigl(r-j-(k+q)n_i\bigr)
    \bigl(
        x_{r-j-(k+q)n_i}^{(i)}
        +a_{r-j-(k+q)n_i}^{(i)}
    \bigr)
\\
&\qquad\qquad
    +\frac12
    \left(
        D_{x_{(k+q)n_i+j-r}^{(i)}}
        +\partial_{x_{(k+q)n_i+j-r}^{(i)}}
    \right)
    +(\nu_i-1)\delta_{r,(k+q)n_i+j}
\Bigg]
h_r(-\widehat D_{\boldsymbol x^{(i)}})
\\
&\quad\times
h_q\left(
    \sum_{a=1}^{d}
    \boldsymbol c^{(a)}D_{u_0^{(a)}}
\right)
e^{
    \sum\limits_{h=1}^{N}
    \left\langle
        \boldsymbol a^{(h)},
        D_{\boldsymbol x^{(h)}}
    \right\rangle
    -
    \sum\limits_{a=1}^{d}
    \left\langle
        \boldsymbol c^{(a)},
        D_{\boldsymbol u^{(a)}}
    \right\rangle
}
\tau_{\boldsymbol\nu-e_i}(\boldsymbol x,\boldsymbol u)
\cdot
\tau_{-\boldsymbol\mu+e_i}(\boldsymbol x,\boldsymbol u).
\end{aligned}
\end{equation*}
\end{cor}

\begin{remark}
Setting all toroidal auxiliary parameters
$\boldsymbol c^{(a)}$ equal to zero gives the corresponding
affine $\beta$-reduced identity.
For $N=1$, $k=0$, and $\mu=\nu=1$, this identity agrees
with the $\beta$-reduction considered in \cite{JingLi},
with the toroidal variables regarded as parameters.
\end{remark}

\subsection{Examples of the multicomponent toroidal bosonic hierarchy}
\label{subsec:examples-toroidal-hierarchy}

Let $d=1$, and use the same assumptions on the affine time variables as in the corresponding examples of
Subsection~\ref{subsec:examples-affine-hierarchy}. The term independent of the toroidal auxiliary parameters reproduces the affine Hirota identity. The coefficient of $c_1$ gives additional differential relations involving $u_0$ and $u_1$,
\begin{equation*}
\sum_{i=1}^{N}
\left(
  \mathcal C_i^{[k+1]}D_{u_0}
  -\mathcal C_i^{[k]}D_{u_1}
\right)\tau_{\boldsymbol\nu-e_i}\cdot \tau_{-\boldsymbol\mu+e_i}=0.
\end{equation*}

\begin{example}
Let $N=1$, $d=1$, and $n=2$.
Assume that the relevant tau functions depend only on
$x=x_1$, $y=y_1$, $u_0$, and $u_1$, and set
\[
    x_j=y_j=0\qquad(j\geq2).
\]
\begin{description}
  \item [$\bullet\quad(\mu=\nu=1)$] \quad\\
  For $k=0$, the coefficient of $c_1$ gives
\begin{equation*}
\left[
\left\{
\frac{x}{6}(D_y-D_x)^3
+\frac12(D_x+\partial_x)(D_y-D_x)
\right\}D_{u_0}
-x(D_y-D_x)D_{u_1}
\right]\tau_0\cdot\tau_0=0.
\end{equation*}
Where $\tau_0\ne0$, set $g=\log\tau_0$.
The difference of the affine $a_1$ and $b_1$ equations gives\cite{JingLi}
\[
    g_{xx}-2g_{xy}+g_{yy}=0.
\]
Using this relation, the $c_1$-equation reduces to
\begin{equation*}
\frac12\left[
g_{xyu_0}-g_{xxu_0}
+2g_x(g_{yu_0}-g_{xu_0})
\right]
-x(g_{yu_1}-g_{xu_1})=0.
\end{equation*}
For $k=1$, the coefficient of $c_1$ gives
\begin{align*}
0={}&
\Bigg[
\left\{
\frac{x}{120}(D_y-D_x)^5
+\frac1{12}(D_x+\partial_x)(D_y-D_x)^3
\right\}D_{u_0}\\
&\qquad
-\left\{
\frac{x}{6}(D_y-D_x)^3
+\frac12(D_x+\partial_x)(D_y-D_x)
\right\}D_{u_1}
\Bigg]\tau_0\cdot\tau_0.
\end{align*}

  \item [$\bullet\quad(\mu=1, \nu=2)$] \quad\\
  For $k=0$, the coefficient of $c_1$ gives
\begin{align*}
0={}&
\Bigg[
\left\{
\frac{x}{6}(D_y-D_x)^3
+\frac12(D_x+\partial_x)(D_y-D_x)
+\frac12(D_y-D_x)^2
\right\}D_{u_0}\\
&\qquad
-\left\{x(D_y-D_x)+1\right\}D_{u_1}
\Bigg]\tau_1\cdot\tau_0.
\end{align*}
For $k=1$, the coefficient of $c_1$ gives
\begin{align*}
0={}&
\Bigg[
\left\{
\frac{x}{120}(D_y-D_x)^5
+\frac1{12}(D_x+\partial_x)(D_y-D_x)^3
+\frac1{24}(D_y-D_x)^4
\right\}D_{u_0}\\
&\qquad
-\left\{
\frac{x}{6}(D_y-D_x)^3
+\frac12(D_x+\partial_x)(D_y-D_x)
+\frac12(D_y-D_x)^2
\right\}D_{u_1}
\Bigg]\tau_1\cdot\tau_0.
\end{align*}

  \end{description}

\end{example}

\begin{example}
Let
\[
N=1,\qquad n=2,\qquad k=0,\qquad \mu=\nu=1,
\]
and assume that $\tau_0$ depends only on
$x=x_1$, $z=x_2$, $t=x_3$, $u_0$, and $u_1$. Set
\[
    x_j=0\quad(j\geq4),\qquad
    y_j=0\quad(j\geq1).
\]
The coefficient of $c_1$ gives
\begin{align*}
0={}&
\Bigg[
\left\{
-\frac{x}{6}(D_x^3+2D_t)
-\frac{z}{2}D_x^2D_z
-\frac{t}{40}D_x
 \bigl(D_x^4+15D_z^2+20D_xD_t\bigr)
+\frac12(D_z-\partial_xD_x)
\right\}D_{u_0}\\
&\qquad+
\left\{
xD_x+zD_z+\frac{t}{2}(D_x^3+2D_t)
\right\}D_{u_1}
\Bigg]\tau_0\cdot\tau_0 .
\end{align*}
Where $\tau_0\ne0$ and $t\ne0$, set
$g=\log\tau_0$ and $u=2g_{xx}$.
Using the affine constant-term and $b_1$ equations,
the $c_1$-equation simplifies to
\begin{align*}
0={}&-\frac{x}{6}\bigl(g_{xxxu_0}+2g_{tu_0}\bigr)
-\frac{z}{2}g_{xxzu_0}+\frac12\bigl(g_{zu_0}-g_{xxu_0}\bigr)\\
&-\frac{t}{40}\Bigl(
g_{xxxxxu_0}+10u\,g_{xxxu_0}
+15g_{xzzu_0}+20g_{xxtu_0}
+20u\,g_{tu_0}\Bigr)
\\
&+\frac{t}{2}\bigl(g_{xxxu_1}+3u\,g_{xu_1}+2g_{tu_1}\bigr)
+xg_{xu_1}+zg_{zu_1}.
\end{align*}
\end{example}

\begin{example}
Let
\[
N=2,\qquad [n_1,n_2]=[1,1],\qquad d=1,\qquad k=0,
\qquad \boldsymbol\mu=\boldsymbol\nu=(1,1).
\]
Assume that the relevant tau coefficients are independent
of all higher affine times, and specialize
\[
x_j^{(i)}=y_j^{(i)}=0
\qquad(j\ge2,\ i=1,2).
\]
The toroidal orbit construction satisfies the same
time reduction,
\[
\left(
\partial_{y_1^{(1)}}+\partial_{y_1^{(2)}}
\right)\tau_{\pm e_i}=0.
\]
Hence the affine time dependence is through
\[
x=x_1^{(1)},\qquad z=x_1^{(2)},\qquad
\eta=y_1^{(1)}-y_1^{(2)},
\]
with the toroidal variables $\boldsymbol u$ retained.

The coefficient of $c_1$ gives
\[
\begin{aligned}
0={}&
\Bigg[
\left\{
\frac{x}{2}(D_\eta-D_x)^2
+\frac12(D_x+\partial_x)
\right\}D_{u_0}
-x(D_\eta-D_x)D_{u_1}
\Bigg]\tau_{e_2}\cdot\tau_{-e_2}
\\
&+
\Bigg[
\left\{
\frac{z}{2}(D_\eta+D_z)^2
+\frac12(D_z+\partial_z)
\right\}D_{u_0}
+z(D_\eta+D_z)D_{u_1}
\Bigg]\tau_{e_1}\cdot\tau_{-e_1}.
\end{aligned}
\]
Here $\partial_x$ and $\partial_z$ act on the entire
bilinear expressions to their right.
\end{example}

\subsection{Explicit affine and toroidal orbit solutions}\label{solution}

The orbit constructions in
Propositions~\ref{prop:bosonic-gd-bilinear-identities} and
\ref{prop:toroidal-bilinear-identities} apply to arbitrary $n$,
 partitions of $n$, and formal affine or toroidal group
elements. To obtain explicit coefficient formulas, we specialize to
$n=2$, with partition $[n_1,n_2]=[1,1]$, and choose the root vector
$E_{0,1}s^{-1}$. We first compute the affine orbit vectors
and their scalar tau functions, and then obtain the
corresponding toroidal solutions.

For this specialization, \eqref{eq:multicomponent-reindexing} reads
\[
    \phi_r^{(1)}=\phi_{2r},
    \qquad
    \phi_r^{(1)*}=\phi_{2r}^*,
    \qquad
    \phi_r^{(2)}=\phi_{2r+1},
    \qquad
    \phi_r^{(2)*}=\phi_{2r-1}^*.
\]
By \eqref{eq:free-boson-matrix-realization} and \eqref{eq:affine-embedding},
\begin{align*}
    \iota_2(E_{0,1}s^{-1})
       &=\sum_{j\in\mathbb Z}E_{2j+3,2j+2},\\
    \mathcal X:=\rho_2(E_{0,1}s^{-1})
       &=-\sum_{r\in\mathbb Z}
           :\phi_{-r-1}^{(2)}\phi_r^{(1)*}:.
\end{align*}
Set
\[
    G(\lambda):=\exp(\lambda\mathcal X),
    \qquad
    \tau_j^{[\lambda]}:=G(\lambda)|j\rangle,
    \qquad j=0,\pm1,\pm2.
\]
The reference vectors are given by
\begin{align*}
    |1\rangle
       =\phi_0^{(1)*}|0\rangle,\quad
    |-1\rangle
       =\phi_{-1}^{(2)}|0\rangle,\quad
    |2\rangle
       =\phi_0^{(2)*}\phi_0^{(1)*}|0\rangle,\quad
    |-2\rangle
       =\phi_{-1}^{(1)}\phi_{-1}^{(2)}|0\rangle.
\end{align*}
To compute these orbit vectors, we first determine the vacuum
action of $\mathcal X$ and its commutators with the modes
appearing in the reference vectors. The vacuum conditions and
mode commutators give
\begin{align*}
    \mathcal X|0\rangle
=-\phi_{-1}^{(2)}\phi_0^{(1)*}|0\rangle, &\qquad
    [\mathcal X,\phi_{-1}^{(2)}]
       =[\mathcal X,\phi_0^{(1)*}]=0,\\
    [\mathcal X,\phi_{-1}^{(1)}]
=\phi_{-2}^{(2)},
    &\qquad
    [\mathcal X,\phi_0^{(2)*}]
       =-\phi_{-1}^{(1)*}.
\end{align*}
Hence
\begin{align*}
    G(\lambda)\phi_{-1}^{(1)}G(\lambda)^{-1}
       =\phi_{-1}^{(1)}+\lambda\phi_{-2}^{(2)},\qquad
    G(\lambda)\phi_0^{(2)*}G(\lambda)^{-1}
       =\phi_0^{(2)*}-\lambda\phi_{-1}^{(1)*}.
\end{align*}
Consequently, the vacuum orbit is
\[
    \tau_0^{[\lambda]}
       =\exp\!\left(
          -\lambda\phi_{-1}^{(2)}\phi_0^{(1)*}
         \right)|0\rangle,
\]
and the remaining orbit vectors are
\begin{align*}
    \tau_1^{[\lambda]}
       &=\phi_0^{(1)*}\tau_0^{[\lambda]},\quad\tau_2^{[\lambda]}
=\phi_0^{(1)*}
          \left(\phi_0^{(2)*}-\lambda\phi_{-1}^{(1)*}\right)
          \tau_0^{[\lambda]},\\
    \tau_{-1}^{[\lambda]}
       &=\phi_{-1}^{(2)}\tau_0^{[\lambda]},
\quad
    \tau_{-2}^{[\lambda]}
       =\phi_{-1}^{(2)}
          \left(\phi_{-1}^{(1)}+\lambda\phi_{-2}^{(2)}\right)
          \tau_0^{[\lambda]}.
\end{align*}

We now apply the FMS bosonization to express these vectors
in the time variables and the charge variables $p_1,p_2$.
Set $x=x_1^{(1)}$, $z=x_1^{(2)}$, and
$\eta=y_1^{(1)}-y_1^{(2)}$.
Applying \cite[Lemma~3.7]{Zhang2024} componentwise and using
\eqref{eq:fms-differential-realization}, we obtain
\begin{align*}
    \sigma\!\left((\phi_0^{(1)*})^q|0\rangle\right)
       =(-1)^q p_1^q q!\,h_q(-\boldsymbol{x}^{(1)}),\quad
    \sigma\!\left((\phi_{-1}^{(2)})^q|0\rangle\right)
       =p_2^{-q}.
\end{align*}
Therefore,
\begin{align*}
    \sigma(\tau_0^{[\lambda]})
       =\sum_{q\geq0}\lambda^q
          \left(\frac{p_1}{p_2}\right)^q
          h_q(-\boldsymbol{x}^{(1)})=\exp\!\left[
          -\sum_{r\geq1}\lambda^r x_r^{(1)}
             \left(\frac{p_1}{p_2}\right)^r
         \right].
\end{align*}
Applying the same realization to the remaining vectors gives
\begin{align*}
    \sigma(\tau_1^{[\lambda]})
       &=p_1\left[
           \sum_{r\geq1}r x_r^{(1)}
             \left(\lambda\frac{p_1}{p_2}\right)^{r-1}
         \right]\sigma(\tau_0^{[\lambda]}),\\
    \sigma(\tau_{-1}^{[\lambda]})
       &=p_2^{-1}\sigma(\tau_0^{[\lambda]}),\\
    \sigma(\tau_{-2}^{[\lambda]})
       &=\Big[
          p_1^{-1}p_2^{-1}
          +\lambda p_2^{-2}(x-z+\eta)
         \Big]\sigma(\tau_0^{[\lambda]}),
\end{align*}
and
\begin{align*}
    \sigma(\tau_2^{[\lambda]})
       &=\sum_{q\geq0}\lambda^q p_1^{q+1}p_2^{1-q}
           \Bigg\{-q(q+2)h_{q+2}(-\boldsymbol{x}^{(1)})\\
       &\qquad-\Big[
          qx+(q+1)z+q(q+1)(x-z+\eta)
          \Big]h_{q+1}(-\boldsymbol{x}^{(1)})
          \Bigg\}.
\end{align*}

The scalar tau functions are obtained by collecting the powers
of $p_1$ and $p_2$. From the charge decomposition
\[
    \sigma(\tau_j^{[\lambda]})
       =\sum_{\gamma_1+\gamma_2=j}
           p_1^{\gamma_1}p_2^{\gamma_2}
           \tau_{(\gamma_1,\gamma_2)}^{[\lambda]},
\]
we read off, for every $q\geq0$,
\begin{align*}
    \tau_{(q,-q)}^{[\lambda]}
       &=\lambda^qh_q(-\boldsymbol{x}^{(1)}),\\
    \tau_{(q+1,-q)}^{[\lambda]}
       &=-(q+1)\lambda^qh_{q+1}(-\boldsymbol{x}^{(1)}),\\
    \tau_{(q,-q-1)}^{[\lambda]}
       &=\lambda^qh_q(-\boldsymbol{x}^{(1)}),
\end{align*}
and
\begin{align*}
    \tau_{(q-1,-q-1)}^{[\lambda]}
       &=\lambda^q\Big[
          h_q(-\boldsymbol{x}^{(1)})
          +(x-z+\eta)h_{q-1}(-\boldsymbol{x}^{(1)})
          \Big],\\
    \tau_{(q+1,1-q)}^{[\lambda]}
       &=\lambda^q\Bigg\{
          -q(q+2)h_{q+2}(-\boldsymbol{x}^{(1)})\\
       &\qquad-\Big[
          qx+(q+1)z+q(q+1)(x-z+\eta)
          \Big]h_{q+1}(-\boldsymbol{x}^{(1)})
          \Bigg\}.
\end{align*}
Here $h_{-1}=0$. The $\boldsymbol y$-dependence occurs only
through $\eta$, consistently with
Theorem~\ref{thm:affine-time-reduction}.

We next extend this affine construction to the toroidal representation.
For $\boldsymbol r=(r_1,\ldots,r_d)\in\mathbb Z^d$, set
\begin{align*}
    \mathcal X_{\boldsymbol r}^{\mathrm{tor}}
       :=\rho^{\mathrm{tor}}
          \bigl(E_{0,1}\otimes s^{-1}t^{\boldsymbol r}\bigr)
       =\sum_{h\geq0}
          \rho_2(E_{0,1}s^{h-1})\otimes V_{\boldsymbol r,h}.
\end{align*}
Define
\begin{align*}
    \tau_j^{\mathrm{tor},[\lambda]}
       =e^{\lambda\mathcal X_{\boldsymbol r}^{\mathrm{tor}}}
          (|j\rangle\otimes1),
    \qquad j\in\mathbb Z,
\end{align*}
with the exponential understood as a formal series in $\lambda$.
For brevity, write
\[
    A_{\boldsymbol r}:=
       \exp\!\left(\sum_{a=1}^{d}r_a u_0^{(a)}\right),
    \qquad
    R_1:=\sum_{a=1}^{d}r_a u_1^{(a)},
    \qquad
    \Lambda:=\lambda A_{\boldsymbol r}.
\]
For the five reference vectors, the solutions are
\[
\begin{aligned}
\tau_0^{\mathrm{tor},[\lambda]}
&=
\exp\!\left(
    -\lambda\,\phi_{-1}^{(2)}\phi_0^{(1)*}
    \otimes A_{\boldsymbol r}
\right)(|0\rangle\otimes1),\\[1mm]
\tau_{-1}^{\mathrm{tor},[\lambda]}
&=(\phi_{-1}^{(2)}\otimes1)\,
  \tau_0^{\mathrm{tor},[\lambda]},\\
\tau_1^{\mathrm{tor},[\lambda]}
&=(\phi_0^{(1)*}\otimes1)\,
  \tau_0^{\mathrm{tor},[\lambda]},\\[1mm]
\tau_{-2}^{\mathrm{tor},[\lambda]}
&=\Biggl[
    \phi_{-1}^{(1)}\phi_{-1}^{(2)}\otimes1
    +\lambda\,\phi_{-2}^{(2)}\phi_{-1}^{(2)}
       \otimes A_{\boldsymbol r}
    +\lambda\,(\phi_{-1}^{(2)})^2
       \otimes A_{\boldsymbol r}R_1
  \Biggr]\tau_0^{\mathrm{tor},[\lambda]},\\[1mm]
\tau_2^{\mathrm{tor},[\lambda]}
&=\Biggl[
    \phi_0^{(2)*}\phi_0^{(1)*}\otimes1
    -\lambda\,\phi_{-1}^{(1)*}\phi_0^{(1)*}
       \otimes A_{\boldsymbol r}
    -\lambda\,(\phi_0^{(1)*})^2
       \otimes A_{\boldsymbol r}R_1
  \Biggr]\tau_0^{\mathrm{tor},[\lambda]}.
\end{aligned}
\]
The toroidal scalar tau functions, defined by
\[
    \sigma(\tau_j^{\mathrm{tor},[\lambda]})
       =\sum_{\gamma_1+\gamma_2=j}
           p_1^{\gamma_1}p_2^{\gamma_2}
           \tau_{(\gamma_1,\gamma_2)}^{\mathrm{tor},[\lambda]},
\]
can be expressed in terms of the affine scalar tau functions.
Here $\tau_{\boldsymbol\gamma}^{[\Lambda]}$ denotes the
affine scalar tau function with $\lambda$ replaced by $\Lambda$.

For $q\geq0$,
\begin{align*}
\tau_{(q,-q)}^{\mathrm{tor},[\lambda]}
=\tau_{(q,-q)}^{[\Lambda]},\quad
\tau_{(q+1,-q)}^{\mathrm{tor},[\lambda]}
=\tau_{(q+1,-q)}^{[\Lambda]},\quad
\tau_{(q,-q-1)}^{\mathrm{tor},[\lambda]}
=\tau_{(q,-q-1)}^{[\Lambda]}.
\end{align*}
For $q\geq1$,
\begin{align*}
\tau_{(q-1,-q-1)}^{\mathrm{tor},[\lambda]}
&=\tau_{(q-1,-q-1)}^{[\Lambda]}
  +\Lambda R_1\tau_{(q-1,1-q)}^{[\Lambda]},\\
\tau_{(q+1,1-q)}^{\mathrm{tor},[\lambda]}
&=\tau_{(q+1,1-q)}^{[\Lambda]}
  +qR_1\tau_{(q+1,-q)}^{[\Lambda]}.
\end{align*}
The remaining $q=0$ coefficients are
\[
    \tau_{(-1,-1)}^{\mathrm{tor},[\lambda]}=1,
    \qquad
    \tau_{(1,1)}^{\mathrm{tor},[\lambda]}
       =x_1^{(1)}x_1^{(2)}.
\]
The affine scalar tau functions on the right depend on
$\boldsymbol x^{(1)}$, $\boldsymbol x^{(2)}$, and
$y_1^{(1)}-y_1^{(2)}$.

\section{Conclusion}
\label{sec:conclusion}
We have constructed the affine bosonic hierarchy and
the toroidal bosonic hierarchy from level-$-1$
charged-boson representations of
$\widehat{\mathfrak{sl}}_n$ and
$\mathfrak{sl}_n^{\mathrm{tor}}$.
The bilinear identities for their orbit vectors are
established in
Propositions~\ref{prop:bosonic-gd-bilinear-identities}
and~\ref{prop:toroidal-bilinear-identities}.
For each partition $n=n_1+\cdots+n_N$, component
relabelling and FMS bosonization yield the multicomponent
Hirota equations in
Theorems~\ref{thm:multicomponent-bosonic-modified-gd}
and~\ref{thm:toroidal-hirota}. For $N=1$ and $k=0$, the identities recover those of
the bosonic KP and modified bosonic hierarchies
\cite{JingLi,Zhang2024}.

Beyond the bilinear identities,
Theorem~\ref{thm:affine-time-reduction} establishes
a reduction of the time variables for the scalar tau
functions associated with affine orbit vectors
$\tau_j$ with $|j|\leq n$:
\[
    \sum_{i=1}^{N}
    \frac{\partial\tau_{\boldsymbol\gamma}}
         {\partial y_{kn_i}^{(i)}}=0,
    \qquad k\geq1.
\]
Consequently, the times $y_{kn_i}^{(i)}$ enter only
through the differences
$y_{kn_i}^{(i)}-y_{kn_N}^{(N)}$, $1\leq i<N$.
The same reduction holds for the corresponding
toroidal orbit vectors, as discussed in Subsection~\ref{multi-toroidal}
.
This parallels the partition-dependent diagonal time
reduction of the fermionic $[n_1,\ldots,n_N]$-KdV
hierarchy \cite{Kac2023}, with the $y$-times playing
the corresponding role in the present FMS realization.

Under the stated time assumptions, the low-order identities
yield nonautonomous equations in Subsection \ref{subsec:examples-affine-hierarchy} and Subsection \ref{subsec:examples-toroidal-hierarchy}, including the cylindrical
KdV equation, a similarity reduction to Painlev\'e XXXIV,
and coupled multicomponent systems.
We have also obtained explicit affine and toroidal
scalar tau functions from selected group orbits in
Subsection~\ref{solution}.

A natural problem is to compare the multicomponent
affine bosonic hierarchy systematically with the
fermionic $[n_1,\ldots,n_N]$-KdV hierarchy.
Clarifying their relationship at the level of tau
functions, Lax formulation, and symmetry constraints may help to
explain the role of partitions in these constructions.
Another direction is to investigate charged-boson
representations at other  levels and the
associated bilinear identities and tau functions.

{\noindent\bf Acknowledgments}

{\small The author thanks Professors Chao--Zhong Wu (Sun Yat-sen University, China) and Jipeng Cheng (Huaqiao University, China) for their long-term encouragement and support. }\\

{\noindent \bf Conflict of Interest}

The authors have no conflicts to disclose.\\

{\noindent \bf Data availability}

Date sharing is not applicable to this article as no new data were created or analyzed in this study.


\begin{thebibliography}{99}
\bibitem{Adler2004}M. Adler, P. van Moerbeke and P. Vanhaecke, Algebraic Integrability, Painlev\'e Geometry and Lie Algebras, Ergebnisse der Mathematik und ihrer Grenzgebiete, Vol. 47, Springer, 2004.

\bibitem{AlexandrovZabrodin2013}
A. Alexandrov and A. Zabrodin, Free fermions and tau-functions. J. Geom. Phys. 67 (2013) 37--80.

\bibitem{Babelon2003}O. Babelon, D.  Bernard and M. Talon,
Introduction to classical integrable systems. Cambridge University Press, Cambridge, 2003.

\bibitem{BakalovFleisher2015}
B. Bakalov and D. Fleisher, Bosonizations of $\widehat{\mathfrak{sl}}_2$ and integrable hierarchies. SIGMA 11 (2015) 005.

\bibitem{Bakalov2021}
B. Bakalov and S. Kirk, Representations of twisted toroidal Lie algebras from twisted modules over vertex algebras. J. Math. Phys. 62 (2021) 031703.




\bibitem{Billig1999}Y. Billig, An extension of the Korteweg--de Vries hierarchy arising from a representation of a toroidal Lie algebra. J. Algebra. 217 (1999) 40--64.





 \bibitem{Date1983}
E. Date, M. Kashiwara, M. Jimbo and T. Miwa, Transformation groups for soliton equations, Nonlinear integrable systems--classical theory and quantum theory (Kyoto,1981), 39--119, World Sci. Publishing, Singapore, 1983.

 \bibitem{DJKMB}
E. Date, M. Kashiwara, M. Jimbo and T. Miwa, Transformation groups for soliton equations. IV. A new hierarchy of soliton equations of KP--type. Phys. D. 4 (1982): 343--365.

 \bibitem{Dickey2003} L. A. Dickey, Soliton equations and Hamiltonian systems (2nd edition), World Scientific, Singapore, 2003.


\bibitem{Drinfeld}
V. G. Drinfel'd and V. V. Sokolov, Lie algebras and equations of Korteweg-de Vries type. (Russian) Current problems in mathematics, Vol. 24, 81--180, Itogi Nauki i Tekhniki, Akad. Nauk SSSR, Vsesoyuz. Inst. Nauchn. i Tekhn. Inform., Moscow, 1984



\bibitem{FMS}
D. Friedan, E. Martinec and S. Shenker, Conformal invariance, supersymmetry and string theory. Nucl. Phys. B 271 (1986) 93--165.


\bibitem{Harnad2021}
J. Harnad and F. Balogh, Tau functions and their applications.
 Cambridge University Press, Cambridge, 2021.
\bibitem{Hirota2004}R. Hirota, The direct method in soliton theory. Cambridge University Press, Cambridge, 2004.

\bibitem{Hollowood1993}T. Hollowood and J. L. Miramontes, Tau-functions and generalized integrable hierarchies.
Comm. Math. Phys. 157 (1993)  99--117.



\bibitem{Takeshi2001}T. Ikeda and K. Takasaki,
Toroidal Lie algebras and Bogoyavlensky's $(2+1)$--dimensional equation.
Internat. Math. Res. Notices. 7 (2001) 329--369.


\bibitem{Ince1956}
E. L. Ince,
Ordinary Differential Equations.
Dover Publications, New York, 1956.

\bibitem{Iohara2000}K. Iohara, Y. Saito and M. Wakimoto, Hirota bilinear forms with 2--toroidal symmetry. Phys. Lett. A. 254 (1999) 37--46.
\bibitem{Iordansky1959}
S. V. Iordansky, On the asymptotic of an axisymmetric divergent wave in a heavy fluid, Dokl. Akad. Nauk SSSR 125 (1959) 1211--1214.
\bibitem{Jimbo1983}M. Jimbo and T. Miwa, Solitons and infinite-dimensional Lie algebras. Publ. Res. Inst. Math. Sci. 19 (1983) 943--1001.

\bibitem{JingLi}
N. Jing and Z. Li, Tau functions of the charged free bosons. Sci. China Math. 63 (2020) 2157--2176.


\bibitem{Kac1998}
V. G. Kac, Vertex Algebras for Beginners, 2nd ed., University Lecture Series 10, American Mathematical Society, Providence, RI, 1998.

    \bibitem{Kac1990}
V. G. Kac, Infinite-Dimensional Lie Algebras (3rd ed). Cambridge University Press, Cambridge, 1990.


\bibitem{Kac-Peterson}
V. G. Kac and D. H. Peterson, 112 constructions of the basic representation of the loop group of $E_8$. Symposium on anomalies, geometry, topology (Chicago, Ill., 1985), 276--298, World Sci. Publishing, Singapore, 1985.


\bibitem{Kac2003}V. G. Kac and J. W. van de Leur, The $n$-component KP hierarchy and representation theory.  J. Math. Phys. 44  (2003)  3245--3293.

\bibitem{Kac2023}V. G. Kac and J. W. van de Leur, Multicomponent KP type hierarchies and their reductions, associated to conjugacy classes of Weyl groups of classical Lie algebras. J. Math. Phys. 64 (2023) 091702.

\bibitem{Kac1989}
V. G. Kac and M. Wakimoto, Exceptional hierarchies of soliton equations. Theta functions--Bowdoin 1987, Part 1, 191--237,
Amer. Math. Soc., Providence, RI, 1989.


\bibitem{Kakei2002}
S. Kakei, T. Ikeda and K. Takasaki, Hierarchy of (2+1)-dimensional nonlinear Schr\"odinger equation, self-dual Yang-Mills equation, and toroidal Lie algebras. Ann. Henri Poincar\`e. 3 (2002) 817--845.

\bibitem{Kakei2001}
S. Kakei and Y. Ohta,
A differential--difference system related to toroidal Lie algebra.
J. Phys. A. 34 (2001) 10585--10592.


\bibitem{LiuWuZhang2022}
S. Q. Liu, C. Z. Wu and Y. J. Zhang,
Virasoro constraints for Drinfeld--Sokolov hierarchies
and equations of Painlev\'e type.
J. London Math. Soc. 106 (2022) 1443--1500.



\bibitem{Maxon1974}
S. Maxon and J. Viecelli, Cylindrical solitons, Phys. Fluids. 17 (1974) 1614--1616.


\bibitem{Miwa2000Solitons}
T. Miwa, M. Jimbo and E. Date, Solitons: Differential Equations, Symmetries and Infinite Dimensional Algebras, Cambridge Tracts in Mathematics 135, Cambridge University Press, 2000.


\bibitem{Moody1990}R. V. Moody, S. E. Rao and T. Yokonuma, Toroidal Lie algebras and vertex representations. Geom. Dedicata. 35 (1990) 283--307.


\bibitem{Ogawa2008}Y. J. Ogawa,
On the $(2+1)$--dimensional extension of 1--dimensional Toda lattice hierarchy.
J. Nonlinear Math. Phys. 15 (2008) 48--65.

\bibitem{Ohta2003}
Y. Ohta, Discretization of toroidal soliton equations. J. Nonlinear Math. Phys. 10 (2003) 143--148.



\bibitem{Takasaki2018}
K. Takasaki, Toda hierarchies and their applications. J. Phys. A. 51 (2018): 203001.
\bibitem{Takasaki2010}K. Takasaki,
Two extensions of $1$D Toda hierarchy.
J. Phys. A 43 (2010) 434032.

\bibitem{Kroode1986}
F. ten Kroode and M. J. Bergvelt, The homogeneous realization of the basic representation of $A^{(1)}_1$ and the Toda lattice. Lett. Math. Phys. 12 (1986)   139--147.
\bibitem{Kroode-gln}
F. ten Kroode and J. van de Leur, Bosonic and fermionic realizations of the affine algebra $\hat{gl}_n$. Comm. Math. Phys. 137 (1991) 67--107.
\bibitem{vanCKP}
J. van de Leur, A. Y. Orlov and T. Shiota, CKP hierarchy, bosonic tau function and bosonization formulae. SIGMA Symmetry Integrability Geom. Methods Appl. 8 (2012):  036.

\bibitem{Moerbeke1991}
P. van Moerbeke, Integrable foundations of string theory. Lectures on integrable systems, 163-267, World Sci. Publ., River Edge, NJ, 1994.


\bibitem{Wang2025}
S. Wang, W. Guan and J. P. Cheng, Bosonic construction of CKP tau function. Nonlinearity. 38 (2025) 015009.

\bibitem{WuYang2025}
C. Z. Wu and Y. Yang, Integrable hierarchy for homogeneous realization of the toroidal Lie algebra $\mathcal{L}^{\mathrm{tor}}_{r+1}(\mathfrak{sl}_\ell)$. Stud. Appl. Math. 154 (2025) e70021.

\bibitem{YangCheng2024}
Y. Yang and J. P. Cheng, Bogoyavlensky--modified KdV hierarchy and toroidal Lie algebra $\mathfrak{sl}_2^{\mathrm{tor}}$. Lett. Math. Phys. 114 (2024) 52.

\bibitem{Yang2021}
Y. Yang, L. Geng and J. P. Cheng, CKP hierarchy and free bosons. J. Math. Phys. 62 (2021) 083506.





\bibitem{Yang2024BMTH}
Y. Yang, W. J. Rui and J. P. Cheng, Bigraded modified Toda hierarchy and its extensions. Physica D. 469 (2024) 134343.


\bibitem{Zabrodin2021}
A. V. Zabrodin, Kadomtsev--Petviashvili hierarchies of types B and C. Theoret. Math. Phys.  208 (2021)  15--38.


\bibitem{Zhang2024}
Y. Y. Zhang, J. P.  Cheng, S. F. Shen and J. Hu,
Modified bosonic integrable hierarchy.
J. Geom. Phys. 201 (2024) 105199.








\end{thebibliography}
\end{document}